\PassOptionsToPackage{table}{xcolor}
\documentclass[manuscript,nonacm]{acmart}

\usepackage{amsmath}
\usepackage{array}
\usepackage{booktabs}
\usepackage{colortbl}
\usepackage{enumitem}
\usepackage{float}
\usepackage{fontawesome5}
\usepackage{graphicx}
\usepackage{makecell}
\usepackage{longtable}
\usepackage{multirow}
\usepackage{siunitx}
\usepackage{subcaption}
\usepackage{tabularx}
\usepackage{threeparttable}
\usepackage{xspace}
\usepackage[table]{xcolor}
\definecolor{rowhead}{gray}{0.82}
\definecolor{rowalt}{gray}{0.93}
\definecolor{Red}{HTML}{A7584D}
\definecolor{techColor}{HTML}{3B82F6}

\usepackage[normalem]{ulem} %

\newif\ifshowchanges
\showchangesfalse

\ifshowchanges
  \newcommand{\revadd}[1]{\textcolor{blue}{#1}}
  \newcommand{\revdel}[1]{\textcolor{red}{\sout{#1}}}
  
\else
  \newcommand{\revadd}[1]{#1}
  \newcommand{\revdel}[1]{}
  
\fi

\AtBeginDocument{%
  }

\setcopyright{none}
\copyrightyear{2026}
\acmYear{2026}
\acmDOI{}

\begin{document}

\title[Tracing AI-Assisted Codes to Multimodal Interview Evidence]{Tracing AI-Assisted Codes to Multimodal Interview Evidence: A Usability Study of ChromaScribe}
\subtitle{Preprint, 2026}
\author{Ester Chen}
\email{esterchen@mail.rit.edu}
\affiliation{%
  \institution{Rochester Institute of Technology}
  \city{Rochester}
  \state{New York}
  \country{USA}
}

\author{Nikita Bhyri}
\email{nb5377@g.rit.edu}
\affiliation{%
  \institution{Rochester Institute of Technology}
  \city{Rochester}
  \state{New York}
  \country{USA}
}

\author{Vidhi Rathod
}
\email{vrathod@seattleu.edu}
\affiliation{%
  \institution{Seattle University}
  \city{Seattle}
  \state{Washington}
  \country{USA}
}

\author{Hidy Kong}
\email{hidy.kong@rit.edu}
\affiliation{%
  \institution{Rochester Institute of Technology}
  \city{Rochester}
  \state{New York}
  \country{USA}
}

\begin{abstract}

Qualitative data analysis (QDA) often requires researchers to interpret multimodal evidence while continuously connecting emerging interpretations to their sources. A rapidly growing body of research explores how AI might support these interpretive activities. However, its role in QDA remains debated because opaque suggestions and weak source links can impede evaluation and researcher control. Motivated by these challenges, we present ChromaScribe, a proof-of-concept user interface for AI-assisted analysis of multimodal interview data. Its color-coded, source-grounded visualization summarizes coded segments across interviews and connects them to synchronized transcript and audio evidence. We conducted an exploratory mixed-methods study with 21 qualitative researchers to examine potential uses of the visualization, desired levels of AI transparency and control, and usability. Participants identified potential uses for the visualization in supporting exploratory and goal-directed navigation, cross-case comparison, pattern recognition, collaboration, and communication. The source-grounded views also allowed participants to inspect AI-applied codes in transcript and audio context, although visual complexity and initial learnability were named as concerns. Regarding AI transparency, participants wanted more information on uncertainty and inner workings as well as concrete disclosures about data storage, reuse, model training, and bias. In an exploratory comparison, eight of 12 participants in the non-tech group and one of nine in the tech-related group selected the highest rating for desired explanation detail. Regarding initial usability, ChromaScribe received a mean System Usability Scale score of 79.9. Together, these findings suggest a role for visualization in making AI-assisted QDA more inspectable and steerable while preserving researchers' interpretive responsibility. Based on the findings, we identify design priorities for human-centered intelligent QDA interfaces: connecting AI outputs to source evidence, guarding against misleading quantification, disclosing uncertainty and data practices, and offering layered explanations.

\end{abstract}

\ccsdesc[500]{Human-centered computing~Information visualization}
\ccsdesc[300]{Human-centered computing~Empirical studies in visualization}
\ccsdesc[300]{Human-centered computing~Usability testing}

\keywords{multimodal qualitative data analysis, computer-assisted qualitative data analysis software (CAQDAS), source-grounded visualization, AI-assisted qualitative coding, AI transparency, formative usability evaluation}

\maketitle

\section{Introduction}
Qualitative data analysis (QDA) is essential for understanding complex human experiences in domains such as healthcare, education, and human-computer interaction \cite{denzin2018sage}. When conducting QDA, particularly with multimodal data such as transcripts, audio, and behavioral signals, researchers must interpret meanings that unfold across modalities, time, and context \cite{blandford2016qualitative, paulus2014digital}. Qualitative researchers who relied primarily on transcripts described the effort of locating corresponding passages in audio or video recordings \cite{puranik2025assistant}. The design challenge is therefore not simply to summarize more data, but to help researchers move between high-level patterns across the dataset and the low-level situated evidence needed to interpret them.

Artificial intelligence (AI)-enhanced computer-assisted qualitative data analysis software (CAQDAS) can surface patterns and reduce manual work. In interviews, qualitative researchers described how retaining control of coding decisions shaped their preferences for AI assistance \cite{puranik2025assistant}. Their concerns include accuracy (e.g., hallucinations and misrepresentation), explainability, and data ethics (e.g., privacy, bias, and accountability) \cite{morgan2023exploring, davison2024ethics, bergman2024questions, sun2024hallucination}. Prior research examines how performance metrics and visualizations inform trust in AutoML \cite{drozdal2020trust}, how interactive feedback affects user satisfaction in a Tic-Tac-Toe system \cite{guo2022building}, and how the effects of explanations on task performance vary with user characteristics \cite{farmer2026who}. In QDA, transparency must consequently be actionable within the analytic workflow, where researchers inspect how suggested codes relate to source material, revise those suggestions, and retain authority over the resulting interpretation.
Prior work has used interactive views to explain algorithmic behavior \cite{schor2022making,bhat2024designing}, organize LLM outputs at multiple levels \cite{suh2023sensecape}, and show patterns in multimodal behavior on timelines \cite{Lee16Plexlines}. We examine how interactive visualization can help researchers trace AI-assisted codes to interview evidence. In this paper, \textit{source-grounded visualization} refers to an interactive, color-coded representation that organizes AI-assisted coding outputs and enables visual patterns to be traced back to the underlying transcript and audio evidence. Beyond providing a visual summary, it can act as an interaction layer for moving between overview and evidence, allowing researchers to inspect and refine AI-applied codes while they retain responsibility for interpreting, revising, and applying codes \cite{puranik2025assistant}.

To investigate this interaction approach, we introduce \textit{ChromaScribe}\footnote{The name \textit{ChromaScribe} combines \textit{chroma}, referring to color and visual analytics, with \textit{scribe}, emphasizing transcription and interpretation. \textit{ChromaScribe} is available upon request.}, a proof-of-concept intelligent user interface for multimodal interview data. ChromaScribe uses machine learning to suggest and apply codes to transcripts while enabling researchers to review, revise, and override them.

We conducted a mixed-methods study with 21 researchers from disciplines including HCI, sociology, and public health. Given the concerns about AI accuracy, explainability, and data ethics, we examined not only how participants used the visualization to navigate and inspect multimodal evidence, but also the level and type of transparency they desired to assess and steer AI-assisted coding in practice. Through task-based exploratory sessions and semi-structured interviews with ChromaScribe, we addressed the following research questions:
\begin{itemize}
        \item \textbf{RQ1:} What are the perceived benefits and uses of thematic visualization that synchronizes multimodal data in AI-assisted qualitative data analysis? 
        
        \item \textbf{RQ2:} When involving AI in QDA, what are qualitative researchers' desired levels of transparency in terms of accuracy, explainability, and data ethics?

        \item \textbf{RQ3:} How do qualitative researchers perceive the initial usability and workflow feasibility of a visualization-based AI-assisted qualitative analysis interface relative to their prior experiences with traditional CAQDAS?

\end{itemize}

Participants described the visualization as supporting multimodal navigation, analytic comprehension, collaboration through shared artifacts, and the communication of findings. Transparency expectations differed descriptively between two post-hoc participant groups (tech-related vs. non-tech), with the non-tech group tending to request more detailed explanations. Participants also described ChromaScribe as approachable relative to CAQDAS they had previously used. Together, these findings frame inspectability, steerability, and researcher control as connected interface requirements rather than separate features. Here, \textit{steerability} refers to researchers' ability to revise, reject, or override AI-applied codes. Our contributions are as follows:
\begin{itemize}%
    \item We identify \textbf{perceived roles for source-grounded visualization in multimodal qualitative analysis}, including overview-to-evidence navigation, pattern inspection, and shared visual artifacts, while surfacing tensions involving over-quantification, visual complexity, and learnability.
    
    \item We provide \textbf{a focused examination of actionable AI transparency requirements} regarding accuracy, explainability, and data ethics, as a basis for designing inspectable AI assistance. Exploratory group differences and substantial within-group variation indicate that interfaces should adapt the detail of transparency to context rather than impose a fixed explanation.
    
    \item We present \textbf{design implications for inspectable and steerable multimodal QDA interfaces}, including guardrails against misleading quantification, configurable explanations, source traceability, and future investigation of domain-specific, locally deployed language models.
\end{itemize}

\section{Related Work}
This section situates our work at the intersection of three lines of research: (1) CAQDAS support for multimodal navigation, (2) AI assistance for qualitative research tasks, and (3) transparency and user control in AI-based systems. %

\subsection{Limitations of Current CAQDAS for Multimodal QDA}
Qualitative analysis tools such as ATLAS.ti, NVivo, and MAXQDA help researchers store, organize, search, and code large qualitative datasets \cite{jiang2021supporting, antoniadou2017,oliveira2015thematic}. How researchers use these features depends on the needs of the project, their research approach, and their familiarity with the software \cite{o2020demystifying}.

Audio and video preserve affect, pacing, and nonverbal cues that help researchers interpret transcripts \cite{craig2021engaging,costa2019hello}. ELAN, Transana, and MAXQDA synchronize transcripts with recordings \cite{ELANGuide2018,Rush2014Transana,MAXQDA_SyncTranscript}. In interviews, Puranik et al.\ found that qualitative researchers relied primarily on transcripts and described the effort of locating relevant moments in recordings \cite{puranik2025assistant}.%
Prior work argues that transcripts may need contextual notes (e.g., timestamps, gestures, and references to objects) to support cross-modal analysis \cite{antoniadou2017}. Wang et al.'s work on EASEL showed that integrating automatic gesture segmentation and recognition into a timeline-based video annotation interface could reduce temporal annotation effort~\cite{wang2018easel}. In Condens, tagging a transcript passage creates an audio or video clip for that passage.\footnote{Condens Help Center, \href{https://condens.io/help/using-condens/structuring-and-analyzing/structuring-data-with-tags/}{Structuring data with highlights and tags}.} Kim et al. found that linking paper passages to talk-video segments in Papeos facilitated navigation and helped readers write more comprehensive summaries \cite{kim2023papeos}. Our visualization similarly links corpus-level coding patterns to synchronized transcript and audio evidence so researchers can move between patterns and source passages. We examine how it can support cross-case comparison and inspection of AI-assisted coding without requiring researchers to navigate sequentially among interviews and recordings.

\subsection{AI Assistance and Transparency in QDA}
Drawing on interviews with qualitative researchers, Jiang et al. proposed AI support for repetitive tasks and tools that surface excerpts and potential disagreements for collaborative discussion \cite{jiang2021supporting}. Cody combines researcher-authored rules with supervised learning to suggest code applications for unseen passages \cite{rietz2021cody}. Aeonium uses visual analytics to help collaborators locate ambiguous passages and coding disagreements \cite{drouhard2017aeonium}. Researchers have explored LLM-based workflows for qualitative coding and theme development \cite{rasheed2024can}. Interviews with qualitative researchers identify where they would welcome AI assistance \cite{kirsten2025assistanceautonomyresearcher}. Much of this work targets specific subtasks of QDA (e.g., proposing codes, extending a codebook, or flagging areas for review) while keeping researchers responsible for the interpretive decisions that turn codes into findings. Xiao et al. combined GPT-3 with expert-drafted codebooks for deductive coding and reported fair-to-substantial agreement with expert-coded results in their case study \cite{xiao2023qualitative}. Annota combined peer-derived labels with AI hints to support learners' qualitative coding decisions \cite{palea2024annota}. 
This line of research positions AI as a scaffold for specific qualitative tasks rather than a replacement for human interpretation \cite{marathe2018semi}. They also make the division of labor between system suggestions and researcher judgment a central interface question, motivating our focus on interface mechanisms for inspection, revision, and overview-to-evidence tracing in AI-assisted multimodal QDA.

As AI support becomes more accessible and more integrated into analysis, researchers have raised concerns about accuracy, explainability, and ethics \cite{gao2023, Kirsten24Decoding, sun2024hallucination}, and have resisted ``black-box'' systems that obscure analytical reasoning~\cite{morgan2023exploring, davison2024ethics}.
Combining transcripts with recordings can preserve context needed to interpret participants' words \cite{craig2021engaging}. Generative AI can produce plausible content that lacks evidentiary support \cite{sun2024hallucination}. In AI-assisted QDA, researchers therefore need to check AI outputs against the source material before using them in higher-level interpretations.
Prior work argues that addressing these challenges requires \emph{actionable} transparency: mechanisms that let users probe, verify, and revise AI outputs in context, rather than static explanations that users can only read \cite{schor2022making,bhat2024designing,kulesza2015explanatory}. One line of work promotes \textit{social transparency}, showing how other people use and respond to AI to help users anticipate failure modes and calibrate reliance \cite{ehsan2021expanding}. 
Another line emphasizes \textit{interactive validation} and correction through human-in-the-loop interfaces that make intermediate reasoning visible and editable. For example, Synergi supports mixed-initiative scholarly synthesis by interleaving model suggestions with user-driven organization and revision \cite{kang2023synergi}; WaitGPT helps users monitor and steer a conversational LLM agent in data analysis through on-the-fly code visualization \cite{xie2024waitgpt}; and Kazemitabaar et al. improve steering and verification by decomposing complex analysis goals into explicit, checkable subtasks \cite{kazemitabaar2024improving}. 

In addition to these approaches, prior studies have investigated diverse transparency mechanisms, including performance cues such as metrics and visualizations \cite{drozdal2020trust}, explanation designs that pair rationales with end-user corrections \cite{kulesza2015explanatory}, and editable, interpretable representations (e.g., rules) \cite{guo2022building}. Mixed-initiative designs, where the system proposes adaptations and the user can accept, reject, or edit them, can preserve user control during adaptation \cite{bunt2007supporting}. However, explanation needs and effects vary substantially across users \cite{farmer2026who}. Collectively, these findings frame transparency as something interfaces should tailor and embed into the moments when users decide whether, when, and how to act on AI assistance.
Sensecape uses semantic zoom and hierarchical views to help users explore LLM outputs at multiple levels of detail \cite{suh2023sensecape}.
At the same time, prior work cautions that more transparency is not always better since detailed disclosures can increase cognitive burden, distract from the task, or even induce inappropriate reliance depending on users' goals and prior expectations \cite{kizilcec2016howmuch,bucinca2020proxy,poursabzisangdeh2021manipulating,lai2019human}. Drawing on studies of an emotional analytics system, Springer and Whittaker propose \emph{progressive disclosure}, which presents essential cues first and makes further detail available on demand \cite{springer2020progressive}. In our study, we examine this design tension by eliciting the levels and types of transparency qualitative researchers want, and when they want them, to assess and steer AI assistance during QDA workflows.

\subsection{Visualization for Interpretive Reasoning}
Visualization can help researchers organize and inspect complex information. Prior work describes visual representations as \textit{external memory aids} \cite{scaife1996external}, shifting some structural context from the researcher's working memory to the interface. As a spatial index, visualization can support pattern recognition and reduce interaction costs in the ``foraging loop'' used to locate and organize information \cite{pirolli2005sensemaking,lam2008framework}.
Researchers have also explored visualization for qualitative inquiry. Infographics, word clouds \cite{nguyen2021interactive, chakrabarty2010discourseviz}, cluster displays, and heat maps \cite{o2020demystifying} can distill text-based data. Many such views emphasize post-hoc summaries of prominent topics or word frequencies \cite{nguyen2021interactive}. For instance, DiscourseViz presents topics and trends within a text corpus, which participants found useful for high-level insight \cite{chakrabarty2010discourseviz}. 
The effort of locating passages in recordings motivates a visual path from corpus-level patterns to source material \cite{puranik2025assistant}. In behavioral assessment, EnGaze illustrates how interactive visualizations can help researchers explore multimodal events across time \cite{Kong16Engaze}.

This use of visualization for exploration has increasingly extended to make AI assistance inspectable by externalizing model behavior and intermediate artifacts into interactive representations that people can probe, verify, and correct \cite{schor2022making,bhat2024designing,wexler2019whatif,tenney2020lit,wallace2019allennlpinterpret}. For example, the What-If Tool supports interactive probing of model predictions \cite{wexler2019whatif}, and LIT provides extensible visual analyses for NLP models \cite{tenney2020lit}. Recent HCI systems extend these ideas to text-centric LLM workflows by supporting multilevel exploration of generated content (Sensecape \cite{suh2023sensecape}), monitoring and steering data analysis via on-the-fly code visualization (WaitGPT \cite{xie2024waitgpt}), and interleaving model suggestions with user-driven organization and revision (Synergi \cite{kang2023synergi}).
While this prior work primarily targets textual model outputs, our work extends the application area to AI-assisted multimodal QDA, where visualization could support overview-to-evidence navigation and inspection of applied codes against synchronized transcript and audio sources in context.

In QDA settings, supporting interpretive reasoning further requires spatial orientation and context. Cockburn et al. describe visualization methods for displaying contextual information alongside detailed data, such as \textit{Overview+Detail} interfaces \cite{cockburn2009review}. Portrayal enables users to move between aggregated visual patterns and underlying textual evidence \cite{hoque2023portrayal}, and Lee et al. designed VisPilot to structure comparisons across hierarchical drill-down paths and distinguish local deviations from broader patterns \cite{lee2019vispilot}. Together, these systems motivate overview-to-detail interaction that preserves context while users navigate. What remains underexplored is how to extend these interaction principles to \emph{multimodal} QDA and to AI-assisted coding, where users must repeatedly validate, reinterpret, and revise codes against synchronized source evidence. Our work addresses this gap by exploring source-grounded visualization as an interaction layer for navigation, inspection, and steering in AI-assisted QDA.

\section{Methods}
\subsection{System Design}\label{system-design}

We used \textit{ChromaScribe}, a proof-of-concept intelligent user interface, to examine researchers' perceptions of using source-grounded visualization to make AI-assisted multimodal qualitative data analysis (QDA) more inspectable and steerable. We operationalized this approach through three coupled interaction properties: color-coded encoding of applied codes, overview-to-detail navigation, and direct links from visual segments to synchronized transcript and audio evidence. Six bounded tasks exercised these visualization and AI-assisted coding interactions. They did not reproduce a complete interpretive QDA project.

Prior work on AI for QDA informed the design of ChromaScribe \cite{morgan2023exploring, davison2024ethics, bergman2024questions, sun2024hallucination}. A formative study of AI delegation and multimodal practices in QDA \cite{puranik2025assistant} further informed three design goals (DGs):
\begin{itemize}[topsep=0pt, partopsep=0pt, itemsep=0pt, parsep=0pt, leftmargin=*]
    \item \textbf{DG1. Make AI Assistance More Transparent and Steerable:} Preserve researchers' interpretive agency by allowing them to inspect, revise, and shape the final coding schema rather than accept ``black-box'' outputs.
    \item \textbf{DG2. Support Overview-to-Evidence Navigation:} Move beyond linear, transcript-dependent navigation by synchronizing audio and text for contextual data exploration.
    \item \textbf{DG3. Support Dataset-Wide Inspection to Mitigate Cognitive Bias:}
    Structure the dataset for non-linear exploration so that researchers can inspect code distributions, compare responses, and recognize when interpretations rely on narrow subsets.
\end{itemize}

\subsubsection{AI-Assisted Coding: Transparency and Human Control}
Following established qualitative practices, we distinguish between ``codes'' and ``themes'' \cite{Saldana2021CodingManual, braun2006using}. \textit{Codes} are granular labels assigned to data segments, whereas \textit{themes} are broader patterns synthesized from those codes. ChromaScribe primarily supports the \textit{coding} phase by generating granular suggestions. Researchers remain responsible for the interpretive work of developing broader themes.

For \textbf{DG1}, we used a non-generative natural language processing (NLP) pipeline to suggest codes from transcript text. BERTopic produced initial topic clusters \cite{grootendorst2022bertopic}, and Word2Vec identified related keywords \cite{Mikolov13Distributed, Mikolov13Efficient}. The interface linked transcript passages to the corresponding audio.
To preserve interpretive agency, ChromaScribe follows a human-in-the-loop workflow in which users guide and review AI outputs. This design draws on interactive machine learning, which incorporates focused, frequent, and incremental user feedback \cite{mosqueira2023human}, and on prior work that pairs system suggestions with interpretable user correction and control \cite{bunt2007supporting,guo2022building}. The implemented prototype supported three steps, with human input required between them.%

\textbf{Step 1. Candidate Code Generation:} After transcripts are uploaded, the system identifies latent topics and related keywords and presents an initial round of five to six candidate codes. We bounded the initial set because working-memory research estimates that people can actively maintain only a small number of chunks, from roughly four in later accounts to the classic estimate of seven plus or minus two \cite{cowan2001magical,miller1956magical}. We use this range as a design rationale, not as evidence that five to six suggestions is an optimal setting. Users can review, edit, or add codes before applying the schema to the data (Appendix Fig. \ref{fig:scenario4_custom_coding}). Although qualitative analysts often cluster related codes into themes, this formative prototype used a one-to-one mapping and labeled these items as themes in parts of the interface. In author-written descriptions, we use \textit{code} for a segment-level label and reserve \textit{theme} for a broader interpretive pattern. The study evaluated code suggestion and application, not AI-supported theme development. Hierarchical organization remains future work.

\begin{figure*}[h]
    \centering
    \includegraphics[width=0.9\linewidth]{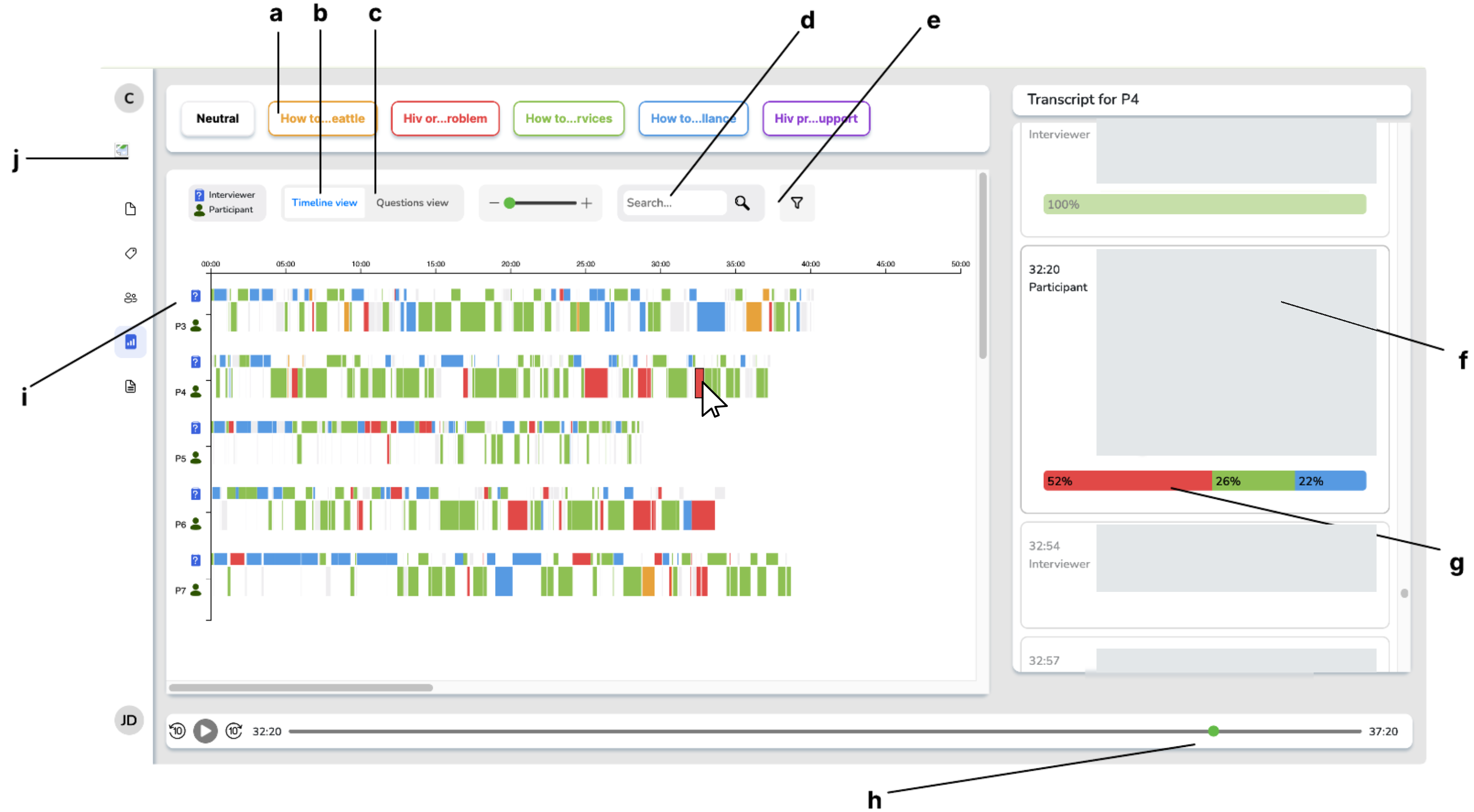}
    \caption{The main visualization page of \textit{ChromaScribe}, an AI-assisted QDA web tool. A color-coded visualization panel (left) and transcript panel (right) show the distribution of \textit{codes} across interviews. \emph{Transcript text is masked to preserve confidentiality.} \textbf{(a)} Code chips dynamically recolor segments. \textbf{(b)} The timeline view shows coded excerpts across each interview. \textbf{(c)} The question view aligns responses by interviewer prompt. \textbf{(d)} The search field locates keywords. \textbf{(e)} The filter menu provides demographic filters. \textbf{(f)} The transcript panel displays the selected excerpt with relevant phrases highlighted. \textbf{(g)} A stacked bar shows uncalibrated cosine-similarity scores for candidate codes, not probabilities or confidence. \textbf{(h)} The audio player provides synchronized playback controls. \textbf{(i)} Paired bars show interviewer and interviewee turns. Color marks the highest-scoring code and gray marks uncoded segments. \textbf{(j)} The sidebar provides project navigation.}
    \label{fig:overall_vis_screenshot}
    \Description{Screenshot showing the ChromaScribe visualization interface with feature labels.}
\end{figure*}

\textbf{Step 2. Code Application:} After the user confirms the code list, the system assigns codes to speaker segments based on semantic similarity. The interface label ``match percentage'' (Fig. \ref{fig:overall_vis_screenshot}g) denotes a cosine-similarity score between a segment embedding and the vector for a defined code. It is not a calibrated probability, confidence estimate, or accuracy measure. Users can review or override code applications in the transcript view at any time (Appendix Fig. \ref{fig:scenario4_custom_coding}).

\textbf{Step 3. Q\&A Tagging:} Cross-case analysis can compare participants' answers to the same question \cite{miles2019qualitative}. ChromaScribe uses a researcher-provided question list to tag question (e.g., ``Q1'') and answer (e.g., ``A1'') segments. These tags structure the \textit{Question View} for cross-case comparison (Fig. \ref{fig:q_view main}). Users can review and adjust all tags before incorporating them into the analysis.

As one prototype transparency mechanism (DG1), the interface displayed the following banner while generating codes: ``We are committed to keeping your data safe and private. Your files are securely stored on our server and are not shared with any third-party systems. AI processes your data locally, and it is not used to train AI.'' We evaluated participants' reactions to this wording, which addressed concerns about what data AI tools store, how they process those data, and whether they use them for model training \cite{puranik2025assistant}. The study did not independently evaluate or validate the banner's security claims, and ``locally'' was not sufficiently specified in the interface; participants' responses to these shortcomings are reported in RQ2.

\subsubsection{Source-Grounded Visualization for Interpretive Reasoning}
The visualization view connects \textbf{DG2} (overview-to-evidence navigation) with \textbf{DG3} (dataset-wide inspection). Its design follows the Visual Information-Seeking Mantra: ``overview first, zoom and filter, then details on demand'' \cite{Shneiderman1996EyesHaveIt}.

\textbf{Overview and Navigation (The Timeline).} The timeline provides a persistent overview of all interviews and their applied codes from which researchers can inspect individual excerpts. The main panel represents each interview as a horizontal timeline (Fig. \ref{fig:overall_vis_screenshot}b). Paired bars show interviewer and interviewee excerpts, defined as turn-taking segments. Each segment uses the color of its dominant code, whereas uncoded segments remain gray (Fig. \ref{fig:overall_vis_screenshot}i).
The layout adapts EnGaze, which synchronizes video with visual summaries of annotated behaviors \cite{Kong16Engaze}. Behavioral annotations correspond to codes, and the examiner-child pair corresponds to the interviewer-interviewee pair. Prior evaluation also showed that this layout supports multimodal navigation and reveals broad patterns. For this exploratory study, each excerpt received one color. Future versions could represent multiple codes by dividing segments horizontally, consistent with common QDA practice.

For the \textbf{zoom and filter} stage, users can toggle code chips, apply demographic filters, and search keywords. The timeline uses \textit{preattentive processing} to support rapid recognition of code densities and distributions that may be difficult to detect in linear text \cite{ware2012information}. It also serves as an \textit{external memory aid} \cite{scaife1996external} and persistent spatial index \cite{kirsh1995intelligent}. This contextual anchor can help researchers remain oriented while completing fine-grained tasks such as audio scrubbing (Fig. \ref{fig:overall_vis_screenshot}h) \cite{cockburn2009review, pirolli2005sensemaking}.

\textbf{Details on Demand.} Selecting a visual segment opens its transcript excerpt, highlights relevant phrases, and cues the audio to the corresponding timestamp (Fig. \ref{fig:overall_vis_screenshot}f and h). This overview-to-source interaction makes an applied code inspectable in its immediate evidence. A stacked bar shows uncalibrated cosine-similarity scores for candidate codes (e.g., 52\% for Code A and 26\% for Code B; Fig. \ref{fig:overall_vis_screenshot}g). The scores served as wayfinding cues; users remained responsible for deciding whether a code fit the excerpt.

Finally, the Q\&A view uses AI-generated structural tags to aggregate and vertically align responses to each prompt (e.g., Q1 and Q2). The matrix places responses to the same prompt in one view to support comparisons across participants.

\subsection{Participants}

We recruited 21 participants (7 women, 11 men, 3 non-binary) in the United States and Canada. Participants came from 12 universities and one nonprofit clinical services organization affiliated with a regional Center for AIDS Research. Participants self-identified as 4 Black or African American, 10 Asian, 6 White, and 1 Other. Their mean age was 29.9 years, and they averaged 4.7 years (\(SD=3.7\)) of qualitative research experience. All had at least one year of experience. Participants reported experience with CAQDAS (e.g., NVivo, ATLAS.ti, MAXQDA), manual coding tools (e.g., spreadsheets or documents), qualitative coding frameworks, or combinations of these.
One participant was Deaf or hard of hearing and used audio-text transcription to support communication. Reported education or career-status categories were bachelor's ($n=3$), master's ($n=9$), Ph.D. ($n=7$), postdoctoral ($n=1$), and Other ($n=1$). Their research areas included human-computer interaction, qualitative health and public health, sociology, anthropology, education, communication, and software engineering. Sixteen participants joined through Zoom, and five participated in person. Appendix Table~\ref{tab:participant-summary} provides a participant overview covering research topics, education, years of qualitative research experience, and reported QDA frameworks and tools.

\subsection{Study Procedure}
Participants completed a pre-study survey before interacting with \textit{ChromaScribe}. After the tasks, they completed a semi-structured interview and a post-study Qualtrics survey.

\subsubsection{Pre-Study: Initial Screening Survey}
The pre-study survey introduced the study objectives and collected participants' qualitative research experience. This information contextualized their subsequent interactions with and perspectives on \textit{ChromaScribe}. The university’s Institutional Review Board (IRB) approved the study, and all participants provided informed consent before the exploratory session.

\subsubsection{Task-Based Exploratory Session}
\textbf{Task Scenario.} Participants analyzed a scenario involving molecular HIV surveillance (MHS), which uses genetic data to track HIV transmission patterns. Although MHS can inform prevention and intervention strategies, it raises ethical, privacy, and equity concerns for communities affected by HIV. The study used an anonymized subset of semi-structured interviews with healthcare workers and people living with HIV about their awareness, perspectives, and concerns regarding MHS; the subset contained paired transcripts and audio labeled P3--P7 for the session.
We selected this dataset as a boundary object because its paired media exercised source-grounded transcript--audio navigation (\textbf{RQ1}) and its ethical sensitivity prompted reflection on AI transparency and data privacy (\textbf{RQ2}). The tasks enabled audio retrieval but did not evaluate interpretation of tone, hesitation, or other paralinguistic cues. Before the session, we introduced MHS, described debates about notice and consent in the public-health practice, and reviewed the nine interview questions. This briefing referred to consent debates surrounding MHS, not to consent for the source interviews or the usability study; the usability study itself received IRB approval and required informed consent.

\textbf{Task Design and Alignment with QDA Workflows.} After the briefing, each participant attempted six tasks across four scenarios covering project setup, exploration, source inspection, and code revision:
(1) \textit{Project Organization} (Tasks 1--2, see Appendix Fig.~\ref{fig:scenario1_setup}), involving the import and synchronization of audio-text pairs and the definition of codes; 
(2) \textit{Multimodal Exploration} (Tasks 3--4, see Appendix Fig.~\ref{fig:scenario2_visualization}). In Task 3, participants identified the interview with the most segments assigned the \textit{HIV Prevention} code. In Task 4, participants searched for \textit{blood test} and listened to the corresponding audio clips. 
(3) \textit{Structured Inquiry} (Task 5, see Appendix Fig.~\ref{fig:question_view_scenario3}), involving the verification of specific participant responses regarding HIV knowledge; and 
(4) \textit{Deep Analysis} (Task 6, see Appendix Fig.~\ref{fig:scenario4_custom_coding}), focusing on close reading and the application of custom codes (e.g., ``precise testing process''). 
The sequence sampled bounded interactions that can occur within qualitative workflows; it was not intended to instantiate the full phases of thematic analysis or to assess theme development. Participants checked selected patterns through close reading and audio playback. Remote participants received prompts through Zoom chat, whereas in-person participants received printed cards.

After freely exploring the web tool, all participants attempted the six tasks and were encouraged to think aloud. In-person participants wore Tobii Glasses 3 after free exploration and completed calibration before the task block. Technical support, when needed, was limited to account access or audio problems and did not provide task prompting. Appendix Table~\ref{tab:study-procedures} describes each task. A note taker assigned one of four protocol labels to each attempt: complete success, success with minor issues, success with major issues, or failure. The protocol did not prespecify operational thresholds for the two issue categories, so we report them descriptively rather than as validated performance levels.

\subsubsection{Post-Study Survey and Interview}

After the tasks, we collected feedback through a quantitative post-study survey and a qualitative semi-structured interview.

\textbf{Post-Study Survey.} Participants evaluated usability using the System Usability Scale (SUS) \cite{Brooke96SUS}. Six additional anchored rating items measured perceived transparency, the importance of understanding system mechanisms, desired explanation detail, perceived AI accuracy, the importance of confidence indicators, and likelihood of future use. These items used endpoints from 1 to 5; the archived response data include several half-point ratings. Supplementary Section~S2 lists the SUS and custom rating items, a question about ChromaScribe's overall usefulness, and open-ended questions about the reason for that rating and the tool's strengths and weaknesses. Supplementary Section~S3 reports descriptive statistics for the six custom rating items.

\textbf{Semi-Structured Interview.} Interviews contextualized the survey ratings. We examined how the source-grounded visualization shaped participants' navigation and analytic processes (RQ1), what information and control they required to assess AI assistance (RQ2), and how they assessed the interface's initial usability and workflow feasibility (RQ3). Participants also evaluated the visualization as a means of \textit{presenting} research findings.
Drawing on Lee and See's trust framework \cite{LeeSee2004}, we examined AI transparency through performance, process, and purpose. Performance transparency concerns communicating accuracy and uncertainty. Process transparency concerns explaining how the system produces analytic suggestions. We extended purpose transparency to data ethics, including model training, data storage and reuse, and institutional or commercial objectives. Participants described the explanation detail they wanted for each dimension (\textbf{RQ2}).
Finally, participants discussed current and desired uses of multimodal data, including video integration. They also compared \textit{ChromaScribe} with traditional tools such as NVivo and with manual workflows. We measured confidence in the AI-assisted tool's ability to produce accurate and reliable results to contextualize participants' experiences and perspectives. Remote participants received a \$30 gift card, and in-person participants received a \$35 gift card for participating in eye tracking.

\subsection{Data Analysis}
We applied the I-VT filter in Tobii Pro Lab (version 25.7.1400) to characterize gaze distributions across areas of interest (AOIs). We excluded two Tobii Pro Glasses 3 recordings with 25\% and 15\% valid gaze samples and summarized the remaining three descriptively.

We calculated each participant's composite SUS score on a 0--100 scale after reverse-coding negatively worded items \cite{Brooke96SUS}; the group mean was then calculated from the participant-level scores. All survey items were presented to all participants. However, one participant left the perceived-accuracy item unanswered, and two participants left the confidence-indicator item unanswered. These missing values therefore reflect item nonresponse rather than omitted data collection. For analysis, the missing perceived-accuracy response was replaced with 2.80, and the two missing confidence-indicator responses were replaced with 4.53; these values are the corresponding rounded observed-item means. All six item analyses therefore used $n=21$. We report means and standard deviations for continuity with the instrument summaries and medians and interquartile ranges for ordinal comparisons. Two-sided Mann--Whitney U tests used the asymptotic approximation with tie and continuity corrections; rank-biserial correlations summarize effect size. Two-sided Spearman correlations assessed associations with years of qualitative research experience. Holm corrections were applied separately across the six group comparisons and the six correlations. We recomputed these analyses in Python 3.11 with SciPy 1.17.1. Supplementary Section~S3 reports descriptive summaries and documents the substitutions for missing ratings. Appendix Tables~\ref{tab:group-comparisons} and~\ref{tab:experience-correlations} report the group comparisons and correlations, respectively, including the Holm-adjusted results.

For exploratory group comparisons, we classified nine participants whose reported research topics centered on computing, HCI, accessibility technologies, digital media or analytics, or technology evaluation as tech-related. The remaining 12 formed a non-tech group. This post-hoc binary grouping compresses heterogeneous fields and is confounded with experience: the tech group averaged 3.39 years of QDA experience, whereas the non-tech group averaged 5.75 years. We therefore interpret group contrasts as descriptive patterns in this sample, not disciplinary effects.

We analyzed the semi-structured interview transcript corpus through thematic analysis in \textit{ATLAS.ti} \cite{Joffe2011}. Two researchers independently coded the transcripts, calculated Krippendorff's alpha before consensus ($\alpha=0.864$), and resolved disagreements through discussion. We use the coefficient as a descriptive agreement check rather than evidence that the resulting interpretations are uniquely valid. The resulting codebook covered usability, visualization effectiveness, and trust in AI-assisted QDA. We used \textit{ATLAS.ti} because \textit{ChromaScribe} was a proof of concept for evaluating bounded interactions rather than a tool for conducting the study's de novo thematic analysis. The mixed-methods synthesis connected rating patterns with participant accounts while keeping statistical findings exploratory.

\section{Results}
We organize our findings around three connected interface requirements: (RQ1) making multimodal data and AI-applied codes inspectable through source-grounded visualization, (RQ2) providing transparency and control that support appropriate reliance, and (RQ3) establishing the initial usability and perceived workflow feasibility of this interaction approach.
\subsection{RQ1: Making Multimodal Evidence Navigable and Inspectable}

In the interviews, participants described how the interactive, color-coded visualization supported multimodal navigation, pattern recognition, and collaborative analysis. They also envisioned using visualizations to present their work. Across these uses, the source-grounded view provided a common interaction mechanism: participants could move from an overview of applied codes to the transcript and audio excerpts needed to inspect them.

\subsubsection{Moving between Overview and Source Evidence}
Visual information search combines exploratory and goal-directed behaviors \cite{Janiszewski1998DisplayCharacteristics, Pfeiffer2014MobileEyeTracking}. Participants similarly used both forms of navigation to complete the tasks, supported by \textit{ChromaScribe}’s synchronized visual, textual, and audio data. During \textbf{exploratory navigation}, participants scanned overall code distributions and looked for surprising or contradictory passages. P3 valued the color-coded overview, describing the benefit as \textit{``efficiency, of course. It doesn’t take much time to write the code or process any data. By using ChromaScribe visualization panel with color coding, we get a clear overview of every code planned for each team. Moreover, it’s incredibly handy that every theme, question, and participant appears on a single screen, so we can access everything at once.''}. Similarly, P11 highlighted both the potential to reduce labor and the value of using the visualization as a gateway to deeper investigation: \textit{``In terms of like the labor that it takes to code all the qualitative data. That would definitely be helpful. but particularly in the sense like where I think it's useful is to be able to segregate data based on the visualization and then, like, I said before, being able to go into more in depth, based on the visualization.''} %
The visualization helped participants select cases to investigate more closely, reducing the need to repeatedly \textit{``fish''} through raw data.

Participants also described how the visualization panel facilitated \textbf{goal-driven navigation}, such as answering a specific interview question or locating a particular quotation. In the \textit{question view}, responses to the same question were vertically aligned across transcripts (Fig.~\ref{fig:q_view main}), enabling rapid comparison on a single page. Participants described the work of locating and bringing together answers from separate transcripts in their usual workflows. As P1 explained, \textit{``[This tool] must reduce my cognitive load, since I don't need to remember or write something. I just need to click, click, and see. Everything is on the table.''} Immediate access to synchronized audio and text from the visualization panel could therefore reduce the mental effort required to recall specific excerpts across transcripts and media.
Participants also described difficulty locating passages when they could not recall particular search terms. In ChromaScribe, researchers could scan interview timelines and use filters for demographics or codes to locate relevant segments. P7 observed that with the integrated design, \textit{“If I cannot remember specific terms [... ChromaScribe] makes it definitely easier''} to locate passages. Selecting a visualization segment opened the corresponding transcript passage and cued the audio in the same view. As P4 remarked, \textit{“If these features can help me do that without opening another tab or going to another website, and it keeps me grounded in the transcripts, it is definitely going to make my analysis a bit more efficient.”} \revadd{In Task 4, participants used these links to locate and listen to audio clips on HIV blood testing. They completed the task in an average of 2~min 7~s.} By reducing the interaction cost of navigating between an AI-applied code and its raw audio context, the visualization provided interactive traceability for inspecting the code against source evidence. %
Despite this overall optimism, some participants anticipated that adapting to the visualization panel would involve a learning curve and could initially reduce efficiency. Because its navigation patterns differed from familiar transcript-based workflows, they wanted additional guidance and structure. P7 found that \textit{“the navigation was a little unintuitive sometimes,”} explaining that, compared with the linear flow of reading text, the visualization felt open-ended and required more time to interpret. Others were uncertain how keyword search would operate in the panel, including whether familiar keyboard shortcuts (i.e., Ctrl + F) would apply.

\subsubsection{Inspecting Patterns and Code Applications through Visual Summaries}
Participants described how the spatial arrangement of color-coded segments, zoom controls, and filters supported faster pattern recognition and more confident, consistent analysis. P10, who had used manual color-coding to supplement standard tools such as NVivo, found that the visualization restored an intuitive gauge of thematic salience: \textit{``Quantitatively, you can actually visualize the intensity or gravity of the themes generated through the color coding... [giving] a clear picture of the weight and intensity with which some themes were generated.''}
Because code prominence and distribution were immediately visible, P12 could \textit{“quickly tell if a theme emerges overall or only in response to a specific question, which helps me distinguish shared and unique participant experiences.”} Participants described this spatial layout as supporting a dataset-wide review of AI-suggested codes. They anticipated using distributions across demographic groups or questions to locate potential anomalies for closer inspection, thereby supporting human oversight of automation.
Building on this faster pattern recognition, P19 added that the visual clarity \textit{“sharpens your analysis,”} suggesting that spatial patterns encouraged more deliberate analytic judgments rather than surface-level coding. P2 similarly noted that the panel \textit{“helps ensure consistency in how codes are applied,”} while P16 felt \textit{“more confident that I’ve coded consistently because I can visually verify overlaps.”} Participants also valued the ability to toggle themes, filter by demographics, and adjust visual complexity. The aggregate gaze maps for Tasks~3 and~4 show localized gaze around the coded timeline and nearby controls (Supplementary Section~S4). P11 particularly appreciated being able to zoom in and narrow the scope of attention, noting:
\begin{quote}
``The color-coding is definitely helpful... you can focus on one particular section and look at the detail. In the timeline view, it gives an overall good picture, but also more detailed pictures... I think that definitely can be helpful in sorting data, especially when you have a lot of interviews and transcription.''
\end{quote} 

Although participants generally valued the visual summary for deriving insights, they raised two principal concerns. First, qualitative researchers were wary of over-quantification. They cautioned that frequency-based visualizations could obscure themes that were less frequent but analytically important. P20 stressed that  \textit{“being most frequent doesn’t mean it’s the most important code,”} underscoring the risk of reducing complex qualitative meaning to numerical counts. Participants nevertheless noted that the timeline retained the temporal and spatial context of codes instead of simply aggregating frequencies in a bar chart, which they viewed as preserving more context than aggregate counts alone.
Second, several participants noted that the interface's visual richness could feel overwhelming, especially to first-time users. P4 reflected, \textit{``To the ordinary eye, this can be quite confusing... the visualization itself... might be overwhelming initially. However, with repeated usage, it becomes beneficial and significantly reduces cognitive load.''} Similarly, P14 commented that \textit{``too much going on at once... especially with similar color shades''} could make interpretation more difficult. These observations indicate a trade-off between visual richness and initial learnability, highlighting the value of adjustable settings and onboarding features that help users calibrate their visual environment.

\subsubsection{Collaborative Sensemaking through Visualization as a Shared Ground}

When asked about collaboration, participants emphasized the visualization panel's potential to provide a shared visual reference that aligns interpretations, streamlines communication, and improves analytic transparency.
Participants described how shared visual cues could synchronize and clarify interpretations across team members. P10 noted that \textit{``seeing color codes helps align our understanding quickly''}.
Similarly, P18 observed that \textit{“if I were collaborating, this would help keep us aligned. Everyone sees the same codes instantly,”} and 
P20 pointed out that such visuals make it \textit{“easier to point things out to colleagues using the same visual reference.”} Participants viewed this shared visual grounding as central to efficient communication. They further envisioned extending the visualization into a provenance record through which collaborators could distinguish an AI-generated initial pass from later human refinements. The evaluated prototype did not implement this history. Participants accordingly proposed several collaborative features. P7 emphasized real-time visibility, stating, \textit{“I would like to see what my collaborator is clicking on and showing... if I don't see the information that they're interacting with, then it's of little value to me.”} Participants also highlighted integrated annotation and robust version control as important for maintaining clarity and transparency. P1 envisioned a system that could \textit{“support independent coding on one single passage, and then when researchers integrate their results together, the system can highlight the differences, just like GitHub,”} allowing collaborators to review, comment on, and resolve changes in a structured way. P8 further suggested tabbed views for comparing different researchers’ coding outputs.

\subsubsection{Communicating Interpretations through Shared Visual Artifacts}
Beyond data analysis, participants found the color-coded visualization engaging and saw potential for communicating with researchers, stakeholders, and broader audiences. Participants viewed the visualization as a shared reference that could accommodate different interpretive positions and function as a ``boundary object'' \cite{Star1989BoundaryObjects}. Their cautions centered on audience and presentation context: P2 warned that a dense view could \textit{``freak [people] out''} without framing, P4 emphasized tailoring it to lay audiences, and P11 wanted finer-grained customization \textit{``based on the audience you are presenting to.''} Performance also mattered: P16 expressed reluctance to rely on complex visuals in live demonstrations. For publications, participants endorsed the visualizations as supplementary evidence (P19: \textit{``Having this as evidence for the data would be great''}) while warning against misleading quantification (P13; P14) and emphasizing the need to preserve context (P7; P8). Proposed enhancements included more detailed summaries (P12), reliability indicators to support academic rigor (P20), and richer export and customization options for venue-specific constraints. They also requested provenance histories through which audiences could inspect datasets, filters, and codebook versions underlying a visual claim. These histories were proposed features; the evaluated prototype implemented source traceability by linking visual marks to transcript and audio excerpts.

\subsection{RQ2: Configuring Transparency to Support Appropriate Reliance and Control}

Participants valued AI's potential to accelerate parts of their workflow but remained concerned about when its outputs should be relied upon and how researchers could intervene. We therefore examined desired transparency across three aspects of AI-assisted CAQDAS: performance, process, and purpose. For exploratory comparisons, we used the post-hoc tech-related and non-tech grouping defined in Methods. The groups differed in experience and contained heterogeneous fields, so their contrasts should not be interpreted as disciplinary effects. Appendix Tables~\ref{tab:group-comparisons} and \ref{tab:experience-correlations} report all six group comparisons and all six correlations.

\subsubsection{Transparency in Performance: Supporting Decisions about Reliance}
We asked participants how confident they were in AI accuracy for QDA and how important it was for AI to communicate its own assessment of that accuracy.
Confidence in AI's ability to produce accurate and reliable results averaged 2.80 (\(SD = 0.89\), $n=21$ after the item-nonresponse substitution described in Methods), indicating cautious perceptions and a continued desire for manual verification. Participants considered confidence or uncertainty indicators important (\(M=4.53, SD=0.80\), $n=21$ after the corresponding item-nonresponse substitutions; 1 = not important at all, 5 = very important).
P18 reported that it is \textit{``5. Extremely important [\dots] We have an ethical responsibility [\dots] to think about the quality of those responses.''} P9 also found uncertainty displays to be extremely important because \textit{``this is moving forward to the transparency''}; P19 wanted a \textit{``4 \dots to see how confident it is''} and deeper per-conclusion rationales \textit{``I wanted a detailed explanation of how the AI arrived at each conclusion''}. Many saw these metrics as especially valuable for novice researchers, helping them decide when to double-check AI outputs. P17 explained: \textit{``There should be a confidence score... ‘Okay, it is matching, but are you sure? What's your percentage on that?’''} Similarly, P21 noted: \textit{``If it's giving you a whole bucket of 60\% certainty, then you really, really have to look over everything it's done.''} Because confidence cues help researchers decide when to trust or double-check outputs, several participants envisioned integrating the visualization panel with AI-assisted automation to streamline workflows, particularly when automated suggestions aligned closely with their analytical intentions. However, some participants, such as P14, questioned the utility of numerical certainty in a domain as interpretive as qualitative research: \textit{``Confidence is not my favorite measure... there’s no correct answer... but it’s nice to know when things are more borderline.''}

Exploratory analysis suggested that experience covaried with some ratings. Research experience was negatively associated with confidence in AI accuracy (Spearman's $\rho=-0.63$, $p=.002$, Holm-adjusted $p=.013$, $n=21$). The association with future-use intent was weaker and did not remain below .05 after correction ($\rho=-0.45$, $p=.040$, Holm-adjusted $p=.202$, $n=21$). In the post-hoc group comparison, the tech-related group reported higher perceived accuracy (Tech: $M=3.33$, $SD=0.71$, $n=9$; Non-tech: $M=2.40$, $SD=0.81$, $n=12$; Mann--Whitney $U=88.0$, $p=.014$, Holm-adjusted $p=.084$, rank-biserial $r=.63$). Participants also described concerns about qualitative interpretation. As P11 explained:
\begin{quote}
I don't think AI can do the work that the researchers are doing, particularly qualitative. I think AI can be more helpful and intuitive when it comes to quantitative work, because it's more black and white rather than qualitative work, where there is a lot of interpretation and less reporting. [\dots] So I think it also depends on what area you're in. As a social science researcher, I definitely think AI cannot understand the interpretation and the analysis in the same sense.
\end{quote}

\subsubsection{Transparency in Process: Explainability and Human Control}
Participants strongly endorsed the importance of understanding AI's inner workings (\(M=4.29, SD=1.15\); 1 = not important at all, 5 = very important). On the survey item about explanations for ``AI-generated codes and themes,'' participants gave a mean rating of 4.00 out of 5 (\(SD=1.11\); 1 = no explanation needed, 5 = full transparency). Expectations nevertheless varied between the two post-hoc participant groups (tech-related vs. non-tech). Descriptively, the non-tech group expressed stronger preferences for explanation detail than the tech-related group.
Most non-tech researchers (10 of 12) considered understanding the inner workings ``very important'' (5 on the scale). Eight non-tech researchers preferred the most detailed explanation, compared with only one of nine tech-related researchers. Non-tech researchers framed this need in terms of accountability to participants and peer reviewers. Some also wanted full transparency about the underlying algorithm because of privacy (P8: \textit{``I would want a fully transparent offline model''}) and trust (P18: \textit{``I’m very leery about giving full trust to anything AI generated at this stage''}). P21 was a notable exception, preferring the minimum level (i.e., 1: no explanation needed) because they would avoid features they did not understand or would treat outputs as suggestions requiring review. Tech researchers, by contrast, prioritized unobtrusive, ``just enough'' explanations because detailed justifications could interrupt analytic flow. For example, P6 said \textit{``I don't think it should be fully explained (3). But I may want [\dots] important structure of the method.''} Two participants proposed flexible access to detail, either as \textit{``an add-on''} (P15) or \textit{``on demand''} (P5). Their accounts motivate progressive transparency as a design proposal: keep essential information visible while allowing researchers to request additional detail. This within-study variation is consistent with Farmer and Ho's finding that explanation effectiveness can depend on user characteristics \cite{farmer2026who}.

When asked whether they wanted to modify the underlying algorithm, 8 of 21 participants (38\%) wanted the option to view or change it, whereas the remaining 62\% preferred an out-of-the-box solution. Many described a time–effort trade-off. As P7 noted, \textit{``If I find a model is not doing its job, then I would want to fine-tune it, but at the end of the day I don't want to spend time on that [\dots] I want to use the car to drive, not fix the car.''} Several participants, including those comfortable with technology, wanted greater agency through prompts or post-hoc edits without directly modifying the model.
For example, P1 said, \textit{``as a tool user, I don't want to modify the model [\dots]. I give feedback, delete what I don't like, and the model should learn and upgrade itself.''} P21 doubted the utility of deep access for most users: \textit{``most of the people are not going to be able to [modify the model] it would probably be a pointless feature.''}
Those who favored modifiability emphasized domain adaptation and methodological fit. As P6 noted, \textit{``sometimes the interview content is very specific [\dots] using a very fancy word for the research [\dots]. If we could customize this algorithm by using a specific word or a specific library [\dots] it's going to be more helpful for a very niche area of the research.''} Others (P12, P20) wanted parameter- or command-level control to align AI's analytic behavior with specific interpretive frameworks. P2 additionally envisioned, \textit{``If that's an open-source system with a community behind it [\dots] people can work together to improve the algorithm [\dots] being able to make some tweaks would be cool.''}

\subsubsection{Transparency in Purpose: Privacy, Security, and Ethical Data Use}
Regarding data transparency, participants wanted to know where model knowledge originated and how training corpora might encode bias or erase cultural nuance. They distinguished source traceability---linking a code to its exact source text (P12)---from broader provenance information about dataset composition, model inputs, and transformation histories (P8). As P8 put it, \textit{``you need to know the biases that the AI might have [\dots] pre-trained on a large dataset [\dots] might incorporate the perspectives of a certain group of people.''} Non-tech researchers worried that general-purpose models might mishandle field-specific terminology or prioritize frequency over interpretive significance. Some participants proposed field-specific customization as a mitigation strategy, such as incorporating glossaries or domain lexicons into training data. They also emphasized that reflexive thematic analysis requires explicit researcher positionality, which P8 did not expect an AI system to be able to reproduce.

These transparency concerns extended to ethical and regulatory issues, particularly the handling of sensitive data and IRB compliance. Participants wanted concrete assurances about storage, access control, and breach prevention. As P10 stressed: \textit{``The only ethical concern... is the preservation of this data such that it doesn't find its way out of the system to expose the participant.''} P11 questioned whether uploaded data might be repurposed for training: \textit{``Are you using other interviews... to then train your AI, which I probably believe would be the case.''} Common risk-mitigation practices included redacting identifiers before upload (P15) and scrutinizing privacy agreements (P10). Several participants wanted configuration presets aligned with IRB protocols (e.g., default anonymization and local encryption) and documentation suitable for inclusion in IRB submissions.

Finally, participants stressed that meaningful transparency requires concrete, non-boilerplate disclosures about data use. P21, for example, perceived the prototype disclosure banner in \textit{ChromaScribe} as \textit{``boilerplate''} and uninformative because it contained mostly high-level information. Participants instead requested more detailed disclosures, and some preferred institution-hosted or on-device processing when feasible.

\subsection{RQ3: Initial Usability and Perceived Workflow Fit of the Interaction Approach}
\subsubsection{Initial Interaction Usability}

Participants generally agreed with positive SUS statements and disagreed with negative ones, producing a mean SUS score of \textbf{79.88} (Appendix Table~\ref{tab:sus_avg_scores}) after participant-level scoring \cite{Brooke96SUS}. The item about how much participants needed to learn before using the tool had the lowest reverse-coded mean (3.43 out of 5) and the widest spread across responses (sample SD = 1.47, Appendix Table~\ref{tab:sus_avg_scores} and Fig.~\ref{fig:sus-graph}).
Beyond the SUS scores, participants described the interface as easy to learn, neat, and organized, with a low barrier to entry because the browser-based tool required no installation. Echoing this emphasis on simplicity, P8 noted that \textit{``traditional tools can overwhelm newcomers with all these extra features, whereas \textit{ChromaScribe} felt a bit more intuitive.''} %
Combined with synchronized visualization, most participants described a human-in-the-loop role for ChromaScribe's AI rather than full automation. AI-assisted coding offered a useful \textit{``first-level pass''} for sorting, categorization, and recall, while source inspection and code editing preserved space for interpretation. Across six tasks (Appendix Table~\ref{tab:task-status-time-21}), 125 of 126 attempts ended in completion (99\%): 76 were recorded as complete success, 40 as success with minor issues, and nine as success with major issues. One attempt ended in failure.

\subsubsection{Retrospective Perceptions Relative to Traditional CAQDAS}
Participants reported strong interest in adopting an AI-assisted, visualization-focused workflow (\(M = 4.48, SD = 0.73\); 1 = very unlikely, 5 = very likely to use the tool if available). In interviews, participants described \textit{ChromaScribe} as more approachable and less cognitively taxing than CAQDAS they had previously used. They attributed these impressions to its streamlined layout, drag-and-drop import, and close audio--transcript pairing. P10 summarized: \textit{``so easy to use... not that complicated as compared to NVivo,''} while P2 appreciated not being \textit{``overwhelm[ed] with hundreds of tabs''} because the visualization panel supported cross-case analysis without requiring every relevant transcript to be opened in a separate tab. Participants also rated ease of use favorably on SUS Q3 (mean 4.43/5.00).

AI-generated codes were commonly seen as \textit{``a good starting point [and a] time saver''} (P20). P10 further described the reduced workload: \textit{``the qualitative data, which always had a lot of people, had a lot of work to do. Like I said, I used to do the thematic analysis manually, whereby I will write down, then generate themes, do the color coding, my shading. So this has actually reduced the whole workload significantly.''}
Participants also anticipated value from export options (e.g., R-based post-processing) and lightweight analytic add-ons (e.g., sentiment analysis) that augment rather than overshadow interpretive practice. At the same time, they emphasized human control: AI assistance should remain steerable and auditable. Several preferred human-developed codebooks for initial interpretation, with adjustable AI assistance for exploration, recall, and visualization rather than direct authorship of themes. Participants also noted that any visualization's utility ultimately depends on the accuracy of the underlying data and coding. P6, for example, questioned the usefulness of the visualization \textit{“if my transcripts are not very well transcribed,”} and noted that \textit{“it’s not 100\% accurate yet.”}

\section{Discussion}
Our findings converge on a central design proposition for human-centered intelligent interfaces for qualitative data analysis (QDA): AI assistance should remain inspectable and steerable wherever it enters the interpretive workflow. Four priorities develop this proposition: (1) connect overview-level patterns to multimodal source evidence, (2) provide human oversight and guardrails against misleading quantification, (3) preserve context as analytical outputs become shared artifacts, and (4) configure transparency and control for different users and research contexts. Appendix Table~\ref{tab:discussion_summary} connects the empirical findings to these design implications.

\subsection{Inspectability through Overview-to-Source Interaction}
Participants found the visualization panel helpful for both exploratory and goal-driven navigation. Synchronized timelines, color-coded segments, and question-aligned views provided overviews and supported pattern identification across interviewees. These findings align with prior work on coordinated multiple views and information-seeking workflows \cite{Roberts2007CMV, Brehmer2013TaskTypology, Heer2012InteractiveDynamics}. In ChromaScribe, however, the overview also served as an entry point to evidence: selecting a visual mark reopened its transcript and audio context.
ELAN, Transana, and MAXQDA link transcripts or time-aligned annotations with source media \cite{ELANGuide2018, Rush2014Transana, MAXQDA_SyncTranscript}. Participants valued opening the corresponding transcript and audio from ChromaScribe's visualization within the same view. They valued the ``details on demand'' design because it made an applied code inspectable against the original excerpt without abandoning the dataset-level view. This source traceability supports scrutiny of AI assistance; the present study did not test whether it improves analytic validity.

QDA tools could therefore coordinate transcript, audio, and timeline views around repeated movement between overview and evidence. Future work could test whether this hierarchical structure extends to video and nonverbal audio cues, building on behavioral visualizations that synchronize media with annotated events \cite{Kong16Engaze}. Such extensions should preserve access to raw media and avoid presenting automated interpretations of behavioral or affective cues as definitive.

\subsection{Steerability and Guardrails Against Misleading Quantification}
Although participants appreciated visual summaries of general patterns, several requested precise counts or statistical summaries of codes. Counts can inform qualitative interpretation when readers can connect them to the excerpts and context that give them meaning \cite{Sandelowski2001DontCount, Maxwell2010UsingNumbers}. Visualization research similarly shows that familiar charts and summaries can mislead when separated from their assumptions and limitations \cite{Nguyen2021VizPitfalls, Correll2019EthicalVis}. Lee et al.'s VisPilot demonstrates how structuring comparisons across drill-down paths can help analysts distinguish local deviations from broader patterns \cite{lee2019vispilot}. QDA interfaces similarly need to keep subset patterns connected to dataset-level context and source excerpts.
This tension was most apparent in the distinction between theme frequency and importance. Frequency-based cues, such as denser color bands or search-result counts, helped some participants understand the dataset. However, prevalence does not determine analytic importance. QDA guidance therefore recommends balancing prevalence with depth, exemplars, and theoretical relevance \cite{Saldana2021CodingManual, Guest2012AppliedThematic, Tracy2010BigTent}.

For source-grounded visualizations to remain steerable, researchers need more than the ability to open a source excerpt. Dual views that present aggregates beside exemplars could reduce overinterpretation, while controls for revising code applications can let researchers act on what they find. Every aggregate, such as a code distribution or participant count, should identify its contributing excerpts, active filters, and codebook or model settings.
We propose three additional guardrails against misleading quantification: \textbf{(1) Support provenance} by progressively disclosing codebook versions, active filters, transformations, and AI model settings; \textbf{(2) Make uncertainty actionable} by linking code-application cues to source excerpts and editing controls; and \textbf{(3) Preserve interpretation} by prompting researchers to explain why excerpts or themes matter and carrying these notes into exports. Together, these proposals connect transparency to corrective action rather than passive disclosure. They extend beyond the prototype's implemented source links and remain design proposals.

\subsection{Extending Inspectability to Shared Analytical Artifacts}
Participants envisioned using visualizations for analysis, conference presentations, and team meetings. This use aligns with prior work on visualization as a rhetorical medium \cite{Hullman2011Rhetoric, Pandey2014Persuasion}. Moving a visualization from analysis to communication, however, changes both its audience and its risks: an overview that helps an analyst locate evidence may appear definitive when presented without context. Systems that support such communication should therefore combine narrative structure, simplification, and inclusive access. Narrative techniques could include annotations that place qualitative context over visual marks, guided sequences, and reader-driven interaction \cite{Segel2010NarrativeViz, Hullman2011Rhetoric}. Users could also switch between a detailed analyst view and a simplified audience view that shows selected themes and codes. Semantic zooming could reveal specific excerpts at greater magnification.
Export options could include static figures, slide-ready images, and interactive packages with links to verbatim quotations and media clips. Retaining those links would extend source inspection from individual analysis to collaborative review and external communication. Audience-facing views should also support simplified layouts and alternative text. Color-vision-safe palettes can improve the accessibility of color-coded views \cite{Wong2011ColorBlindness, Harrower2003ColorBrewer}. These choices can support reliable communication with non-specialist audiences, including policymakers and interdisciplinary collaborators.

\subsection{Progressive Transparency for Appropriate Reliance and Control}

Transparency expectations differed descriptively between the study's two post-hoc participant groups (tech-related vs. non-tech). Participants in the non-tech group often requested more detailed explanations, but the grouping was heterogeneous and confounded with research experience. We therefore interpret this pattern as a prompt for contextual adaptation rather than a disciplinary effect. Across the sample, participants connected data-practice disclosures and deployment preferences to privacy, bias, and IRB concerns.
These results extend findings that users draw on performance information when judging automated systems \cite{drozdal2020trust}, benefit when explanations are coupled with mechanisms for correcting system behavior \cite{kulesza2015explanatory,guo2022building}, and respond differently to explanations depending on their characteristics \cite{farmer2026who}. In QDA, participants linked desired explanation detail to methodological accountability and linked deployment and disclosure preferences to privacy and governance concerns. Progressive transparency could reconcile these needs by presenting essential information by default and making deeper process explanations available on demand.
For intelligent user interfaces used in QDA, disclosures should therefore describe \textit{data collection and flow} (e.g., client-server transfers and encryption), \textit{processing} (e.g., computation location and enforceable training-use policies), \textit{storage} (e.g., location, legal jurisdiction, and access), and \textit{retention} (e.g., deletion schedules). Participants' concerns also motivate research on domain-specific models for specialized terminology and local deployment for data governance.
Overall, human-centered intelligent interfaces for qualitative research should couple configurable AI transparency with controls that let researchers review, revise, or reject system outputs.

\section{Limitations and Future Work}
Our mixed-methods evaluation identifies practical design directions but has several limitations. First, sessions lasted approximately 1 hour and captured initial impressions rather than longitudinal use. The six scripted tasks assessed bounded interactions, not complete interpretive work such as theme development, reflexivity, contradiction resolution, or paralinguistic analysis. Second, the QDA tasks and dataset were predefined and did not come from participants' own fields, which may have shaped their responses. Third, quantitative ratings measured perceptions rather than objective model accuracy, and participants' comparisons with CAQDAS were retrospective rather than controlled. Fourth, the protocol specified four task-outcome labels but did not define thresholds to distinguish minor from major issues prior to data collection. The resulting counts should therefore be interpreted descriptively rather than as validated performance measures. Eye-tracking summaries were likewise descriptive because they were based on three valid recordings. Participants were recruited primarily through universities. Future studies can examine how these design priorities extend to industry settings.
Future work should examine how researchers integrate visualization-based, AI-assisted QDA tools into real projects. Longitudinal studies could test whether initial enthusiasm leads to sustained use and whether transparency and control support appropriate reliance over time. Larger cross-disciplinary comparisons could distinguish broadly shared requirements from field-specific ones, informing default settings, explanation styles, and deployment options. Evaluations should pair subjective judgments with performance on authentic analytic tasks because Bu{\c{c}}inca et al. showed that proxy tasks and subjective measures can give a misleading account of explanation effectiveness \cite{bucinca2020proxy}.

\section{Conclusion}
We introduced \textit{ChromaScribe}, a proof-of-concept intelligent user interface that uses color-coded, source-grounded visualization to make AI-assisted multimodal QDA more inspectable and steerable.
Our exploratory study found that researchers viewed synchronized timelines as navigation maps, shared artifacts for collaboration, and aids for communicating findings. Across these roles, overview-to-source links allowed participants to inspect applied codes in transcript and audio context, while code-editing controls preserved opportunities for revision.
AI transparency preferences differed descriptively between the study's two post-hoc participant groups (tech-related vs. non-tech). Requests for performance information, process explanations, and data-ethics disclosure also varied across participants with different research backgrounds and levels of experience. Thirteen of 21 participants preferred an out-of-the-box solution. Several participants wanted to guide AI assistance by adjusting prompts or editing its outputs. Participants rated the interface favorably and described it as more approachable than CAQDAS they had previously used.
Human-centered intelligent QDA interfaces should pair transparency information with controls for inspecting source evidence and revising or rejecting AI-applied codes. For example, uncertainty cues and process explanations should lead researchers to the relevant transcript and audio, where they can review and edit code applications. Progressive explanations can provide additional details on demand, while guardrails against misleading quantification can reduce the risk that aggregate patterns appear definitive.
Version provenance, domain adaptation, and local or offline deployment remain directions for future investigation. ChromaScribe offers a source-linked interaction approach for keeping AI assistance inspectable and steerable while preserving researchers' interpretive responsibility in multimodal QDA.

\bibliographystyle{ACM-Reference-Format}
\bibliography{sample-base, uist-papers, iui-papers}


\begin{thebibliography}{90}


\ifx \showCODEN    \undefined \def \showCODEN     #1{\unskip}     \fi
\ifx \showDOI      \undefined \def \showDOI       #1{#1}\fi
\ifx \showISBNx    \undefined \def \showISBNx     #1{\unskip}     \fi
\ifx \showISBNxiii \undefined \def \showISBNxiii  #1{\unskip}     \fi
\ifx \showISSN     \undefined \def \showISSN      #1{\unskip}     \fi
\ifx \showLCCN     \undefined \def \showLCCN      #1{\unskip}     \fi
\ifx \shownote     \undefined \def \shownote      #1{#1}          \fi
\ifx \showarticletitle \undefined \def \showarticletitle #1{#1}   \fi
\ifx \showURL      \undefined \def \showURL       {\relax}        \fi
\providecommand\bibfield[2]{#2}
\providecommand\bibinfo[2]{#2}
\providecommand\natexlab[1]{#1}
\providecommand\showeprint[2][]{arXiv:#2}

\bibitem[Antoniadou(2017)]%
        {antoniadou2017}
\bibfield{author}{\bibinfo{person}{Victoria Antoniadou}.}
  \bibinfo{year}{2017}\natexlab{}.
\newblock \showarticletitle{Collecting, organizing and analyzing multimodal
  data sets: the contributions of {CAQDAS}}.
\newblock In \bibinfo{booktitle}{\emph{Qualitative approaches to research on
  plurilingual education}}, \bibfield{editor}{\bibinfo{person}{Emilee Moore}
  {and} \bibinfo{person}{Melinda Dooly}} (Eds.).
  \bibinfo{publisher}{Research-publishing.net}, \bibinfo{pages}{435--450}.
\newblock
\urldef\tempurl%
\url{https://doi.org/10.14705/rpnet.2017.emmd2016.640}
\showDOI{\tempurl}


\bibitem[Bergman et~al\mbox{.}(2024)]%
        {bergman2024questions}
\bibfield{author}{\bibinfo{person}{A.~J. Bergman}, \bibinfo{person}{K.~C.
  McNabb}, \bibinfo{person}{M.~V. Relf}, {and} \bibinfo{person}{M.~H. Dredze}.}
  \bibinfo{year}{2024}\natexlab{}.
\newblock \showarticletitle{``Where No One Has Gone Before'': Questions to
  Ensure the Ethical, Rigorous, and Thoughtful Application of {Artificial
  Intelligence} in the Analysis of {HIV} Research}.
\newblock \bibinfo{journal}{\emph{Journal of the Association of Nurses in AIDS
  Care}} \bibinfo{volume}{35}, \bibinfo{number}{5} (\bibinfo{date}{Sep--Oct}
  \bibinfo{year}{2024}), \bibinfo{pages}{450--455}.
\newblock
\urldef\tempurl%
\url{https://doi.org/10.1097/JNC.0000000000000483}
\showDOI{\tempurl}
\newblock
\shownote{Epub 2024 Aug 6}.


\bibitem[Bhat and Long(2024)]%
        {bhat2024designing}
\bibfield{author}{\bibinfo{person}{Maalvika Bhat} {and} \bibinfo{person}{Duri
  Long}.} \bibinfo{year}{2024}\natexlab{}.
\newblock \showarticletitle{Designing interactive explainable AI tools for
  algorithmic literacy and transparency}. In
  \bibinfo{booktitle}{\emph{Proceedings of the 2024 ACM Designing Interactive
  Systems Conference}}. \bibinfo{pages}{939--957}.
\newblock
\urldef\tempurl%
\url{https://doi.org/10.1145/3643834.3660722}
\showDOI{\tempurl}


\bibitem[Blandford et~al\mbox{.}(2016)]%
        {blandford2016qualitative}
\bibfield{author}{\bibinfo{person}{Ann Blandford}, \bibinfo{person}{Dominic
  Furniss}, {and} \bibinfo{person}{Stephann Makri}.}
  \bibinfo{year}{2016}\natexlab{}.
\newblock \bibinfo{booktitle}{\emph{Qualitative HCI Research: Going Behind the
  Scenes}}. \bibinfo{series}{Synthesis Lectures on Human-Centered Informatics},
  Vol.~\bibinfo{volume}{9}.
\newblock \bibinfo{publisher}{Morgan \& Claypool Publishers}.
\newblock
\urldef\tempurl%
\url{https://doi.org/10.2200/S00706ED1V01Y201602HCI034}
\showDOI{\tempurl}


\bibitem[Braun and Clarke(2006)]%
        {braun2006using}
\bibfield{author}{\bibinfo{person}{Virginia Braun} {and}
  \bibinfo{person}{Victoria Clarke}.} \bibinfo{year}{2006}\natexlab{}.
\newblock \showarticletitle{Using Thematic Analysis in Psychology}.
\newblock \bibinfo{journal}{\emph{Qualitative Research in Psychology}}
  \bibinfo{volume}{3}, \bibinfo{number}{2} (\bibinfo{date}{January}
  \bibinfo{year}{2006}), \bibinfo{pages}{77--101}.
\newblock
\urldef\tempurl%
\url{https://doi.org/10.1191/1478088706qp063oa}
\showDOI{\tempurl}


\bibitem[Brehmer and Munzner(2013)]%
        {Brehmer2013TaskTypology}
\bibfield{author}{\bibinfo{person}{Matthew Brehmer} {and}
  \bibinfo{person}{Tamara Munzner}.} \bibinfo{year}{2013}\natexlab{}.
\newblock \showarticletitle{A Multi-Level Typology of Abstract Visualization
  Tasks}.
\newblock \bibinfo{journal}{\emph{IEEE Transactions on Visualization and
  Computer Graphics}} \bibinfo{volume}{19}, \bibinfo{number}{12}
  (\bibinfo{date}{Dec.} \bibinfo{year}{2013}), \bibinfo{pages}{2376–2385}.
\newblock
\showISSN{1077-2626}
\urldef\tempurl%
\url{https://doi.org/10.1109/TVCG.2013.124}
\showDOI{\tempurl}


\bibitem[Brooke(1996)]%
        {Brooke96SUS}
\bibfield{author}{\bibinfo{person}{John Brooke}.}
  \bibinfo{year}{1996}\natexlab{}.
\newblock \showarticletitle{{SUS}: A 'Quick and Dirty' Usability Scale}.
\newblock In \bibinfo{booktitle}{\emph{Usability Evaluation in Industry}},
  \bibfield{editor}{\bibinfo{person}{Patrick~W. Jordan}, \bibinfo{person}{Bruce
  Thomas}, \bibinfo{person}{Bernard~A. Weerdmeester}, {and}
  \bibinfo{person}{Ian~L. McClelland}} (Eds.). \bibinfo{publisher}{Taylor \&
  Francis}, \bibinfo{address}{London}, \bibinfo{pages}{189--194}.
\newblock
\showISBNx{9780748404605}


\bibitem[Bu{\c{c}}inca et~al\mbox{.}(2020)]%
        {bucinca2020proxy}
\bibfield{author}{\bibinfo{person}{Zana Bu{\c{c}}inca}, \bibinfo{person}{Phoebe
  Lin}, \bibinfo{person}{Krzysztof~Z. Gajos}, {and} \bibinfo{person}{Elena~L.
  Glassman}.} \bibinfo{year}{2020}\natexlab{}.
\newblock \showarticletitle{Proxy Tasks and Subjective Measures Can Be
  Misleading in Evaluating Explainable {AI} Systems}. In
  \bibinfo{booktitle}{\emph{Proceedings of the 25th International Conference on
  Intelligent User Interfaces}} \emph{(\bibinfo{series}{IUI '20})}.
  \bibinfo{publisher}{Association for Computing Machinery},
  \bibinfo{pages}{454--464}.
\newblock
\urldef\tempurl%
\url{https://doi.org/10.1145/3377325.3377498}
\showDOI{\tempurl}


\bibitem[Bunt et~al\mbox{.}(2007)]%
        {bunt2007supporting}
\bibfield{author}{\bibinfo{person}{Andrea Bunt}, \bibinfo{person}{Cristina
  Conati}, {and} \bibinfo{person}{Joanna McGrenere}.}
  \bibinfo{year}{2007}\natexlab{}.
\newblock \showarticletitle{Supporting Interface Customization Using a
  Mixed-Initiative Approach}. In \bibinfo{booktitle}{\emph{Proceedings of the
  12th International Conference on Intelligent User Interfaces}}
  \emph{(\bibinfo{series}{IUI '07})}. \bibinfo{publisher}{Association for
  Computing Machinery}, \bibinfo{pages}{92--101}.
\newblock
\urldef\tempurl%
\url{https://doi.org/10.1145/1216295.1216317}
\showDOI{\tempurl}


\bibitem[Chakrabarty et~al\mbox{.}(2010)]%
        {chakrabarty2010discourseviz}
\bibfield{author}{\bibinfo{person}{Ramkrishna Chakrabarty},
  \bibinfo{person}{Elizabeth Thiry}, \bibinfo{person}{Xiaolong Zhang}, {and}
  \bibinfo{person}{Gaurav Dubey}.} \bibinfo{year}{2010}\natexlab{}.
\newblock \bibinfo{title}{{DiscourseViz}: Supporting the Understanding of
  Public Discourses with Visualization}.
\newblock
\newblock
\urldef\tempurl%
\url{https://www.bx.psu.edu/~rc/Projects_files/DiscourseViz.pdf}
\showURL{%
\tempurl}


\bibitem[Cockburn et~al\mbox{.}(2009)]%
        {cockburn2009review}
\bibfield{author}{\bibinfo{person}{Andy Cockburn}, \bibinfo{person}{Amy
  Karlson}, {and} \bibinfo{person}{Benjamin~B. Bederson}.}
  \bibinfo{year}{2009}\natexlab{}.
\newblock \showarticletitle{A review of overview+detail, zooming, and
  focus+context interfaces}.
\newblock \bibinfo{journal}{\emph{ACM Computing Surveys (CSUR)}}
  \bibinfo{volume}{41}, \bibinfo{number}{1}, Article \bibinfo{articleno}{2}
  (\bibinfo{year}{2009}), \bibinfo{numpages}{31}~pages.
\newblock
\urldef\tempurl%
\url{https://doi.org/10.1145/1456650.1456652}
\showDOI{\tempurl}


\bibitem[Correll(2019)]%
        {Correll2019EthicalVis}
\bibfield{author}{\bibinfo{person}{Michael Correll}.}
  \bibinfo{year}{2019}\natexlab{}.
\newblock \showarticletitle{Ethical Dimensions of Visualization Research}. In
  \bibinfo{booktitle}{\emph{Proceedings of the 2019 CHI Conference on Human
  Factors in Computing Systems}} (Glasgow, Scotland, UK)
  \emph{(\bibinfo{series}{CHI '19})}. \bibinfo{publisher}{Association for
  Computing Machinery}, \bibinfo{address}{New York, NY, USA}, Article
  \bibinfo{articleno}{188}, \bibinfo{numpages}{13}~pages.
\newblock
\urldef\tempurl%
\url{https://doi.org/10.1145/3290605.3300418}
\showDOI{\tempurl}


\bibitem[Costa(2019)]%
        {costa2019hello}
\bibfield{author}{\bibinfo{person}{Rosalina~Pisco Costa}.}
  \bibinfo{year}{2019}\natexlab{}.
\newblock \showarticletitle{"Hello from the Other Side". Listening to Data,
  Slow Science and the Quest for Validity in Qualitative Content Analysis
  Processes}.
\newblock \bibinfo{journal}{\emph{Sentio: An Interdisciplinary Social Science
  Journal}} \bibinfo{number}{1} (\bibinfo{year}{2019}), \bibinfo{pages}{9--14}.
\newblock
\urldef\tempurl%
\url{https://hdl.handle.net/10174/25941}
\showURL{%
\tempurl}


\bibitem[Cowan(2001)]%
        {cowan2001magical}
\bibfield{author}{\bibinfo{person}{Nelson Cowan}.}
  \bibinfo{year}{2001}\natexlab{}.
\newblock \showarticletitle{The Magical Number 4 in Short-Term Memory: A
  Reconsideration of Mental Storage Capacity}.
\newblock \bibinfo{journal}{\emph{Behavioral and Brain Sciences}}
  \bibinfo{volume}{24}, \bibinfo{number}{1} (\bibinfo{year}{2001}),
  \bibinfo{pages}{87--114}.
\newblock
\urldef\tempurl%
\url{https://doi.org/10.1017/S0140525X01003922}
\showDOI{\tempurl}


\bibitem[Craig et~al\mbox{.}(2021)]%
        {craig2021engaging}
\bibfield{author}{\bibinfo{person}{S.~L. Craig}, \bibinfo{person}{L.~B.
  McInroy}, \bibinfo{person}{A. Goulden}, {and} \bibinfo{person}{A.~D. Eaton}.}
  \bibinfo{year}{2021}\natexlab{}.
\newblock \showarticletitle{Engaging the Senses in Qualitative Research via
  Multimodal Coding: Triangulating Transcript, Audio, and Video Data in a Study
  With Sexual and Gender Minority Youth}.
\newblock \bibinfo{journal}{\emph{International Journal of Qualitative
  Methods}}  \bibinfo{volume}{20} (\bibinfo{year}{2021}).
\newblock
\urldef\tempurl%
\url{https://doi.org/10.1177/16094069211013659}
\showDOI{\tempurl}


\bibitem[Davison et~al\mbox{.}(2024)]%
        {davison2024ethics}
\bibfield{author}{\bibinfo{person}{R.~M. Davison}, \bibinfo{person}{H.
  Chughtai}, \bibinfo{person}{P. Nielsen}, \bibinfo{person}{M. Marabelli},
  \bibinfo{person}{F. Iannacci}, \bibinfo{person}{M. van Offenbeek},
  \bibinfo{person}{M. Tarafdar}, \bibinfo{person}{M. Trenz},
  \bibinfo{person}{A.~A. Techatassanasoontorn}, \bibinfo{person}{A.
  D{\'\i}az~Andrade}, {and} \bibinfo{person}{N. Panteli}.}
  \bibinfo{year}{2024}\natexlab{}.
\newblock \showarticletitle{The ethics of using generative {AI} for qualitative
  data analysis}.
\newblock \bibinfo{journal}{\emph{Information Systems Journal}}
  \bibinfo{volume}{34} (\bibinfo{year}{2024}), \bibinfo{pages}{1433--1439}.
\newblock
\urldef\tempurl%
\url{https://doi.org/10.1111/isj.12504}
\showDOI{\tempurl}


\bibitem[Denzin and Lincoln(2018)]%
        {denzin2018sage}
\bibfield{editor}{\bibinfo{person}{Norman~K. Denzin} {and}
  \bibinfo{person}{Yvonna~S. Lincoln}} (Eds.). \bibinfo{year}{2018}\natexlab{}.
\newblock \bibinfo{booktitle}{\emph{The {SAGE} Handbook of Qualitative
  Research} (\bibinfo{edition}{5} ed.)}.
\newblock \bibinfo{publisher}{SAGE Publications}.
\newblock


\bibitem[Drouhard et~al\mbox{.}(2017)]%
        {drouhard2017aeonium}
\bibfield{author}{\bibinfo{person}{Margaret Drouhard},
  \bibinfo{person}{Nan-Chen Chen}, \bibinfo{person}{Jina Suh},
  \bibinfo{person}{Rafal Kocielnik}, \bibinfo{person}{Vanessa Pena-Araya},
  \bibinfo{person}{Keting Cen}, \bibinfo{person}{Xiangyi Zheng}, {and}
  \bibinfo{person}{Cecilia~R. Aragon}.} \bibinfo{year}{2017}\natexlab{}.
\newblock \showarticletitle{Aeonium: Visual Analytics to Support Collaborative
  Qualitative Coding}. In \bibinfo{booktitle}{\emph{2017 IEEE Pacific
  Visualization Symposium (PacificVis)}}. \bibinfo{publisher}{IEEE},
  \bibinfo{pages}{220--229}.
\newblock
\urldef\tempurl%
\url{https://doi.org/10.1109/PACIFICVIS.2017.8031598}
\showDOI{\tempurl}


\bibitem[Drozdal et~al\mbox{.}(2020)]%
        {drozdal2020trust}
\bibfield{author}{\bibinfo{person}{Jaimie Drozdal}, \bibinfo{person}{Justin
  Weisz}, \bibinfo{person}{Dakuo Wang}, \bibinfo{person}{Gaurav Dass},
  \bibinfo{person}{Bingsheng Yao}, \bibinfo{person}{Changruo Zhao},
  \bibinfo{person}{Michael Muller}, \bibinfo{person}{Lin Ju}, {and}
  \bibinfo{person}{Hui Su}.} \bibinfo{year}{2020}\natexlab{}.
\newblock \showarticletitle{Trust in {AutoML}: Exploring Information Needs for
  Establishing Trust in Automated Machine Learning Systems}. In
  \bibinfo{booktitle}{\emph{Proceedings of the 25th International Conference on
  Intelligent User Interfaces}} \emph{(\bibinfo{series}{IUI '20})}.
  \bibinfo{publisher}{Association for Computing Machinery},
  \bibinfo{pages}{297--307}.
\newblock
\urldef\tempurl%
\url{https://doi.org/10.1145/3377325.3377501}
\showDOI{\tempurl}


\bibitem[Ehsan et~al\mbox{.}(2021)]%
        {ehsan2021expanding}
\bibfield{author}{\bibinfo{person}{Upol Ehsan}, \bibinfo{person}{Q.~Vera Liao},
  \bibinfo{person}{Michael Muller}, \bibinfo{person}{Mark~O. Riedl}, {and}
  \bibinfo{person}{Justin~D. Weisz}.} \bibinfo{year}{2021}\natexlab{}.
\newblock \showarticletitle{Expanding Explainability: Towards Social
  Transparency in AI systems}. In \bibinfo{booktitle}{\emph{Proceedings of the
  2021 CHI Conference on Human Factors in Computing Systems}} (Yokohama, Japan)
  \emph{(\bibinfo{series}{CHI '21})}. \bibinfo{publisher}{Association for
  Computing Machinery}, \bibinfo{address}{New York, NY, USA}, Article
  \bibinfo{articleno}{82}, \bibinfo{numpages}{19}~pages.
\newblock
\showISBNx{9781450380966}
\urldef\tempurl%
\url{https://doi.org/10.1145/3411764.3445188}
\showDOI{\tempurl}


\bibitem[Farmer and Ho(2026)]%
        {farmer2026who}
\bibfield{author}{\bibinfo{person}{Torrence Farmer} {and}
  \bibinfo{person}{Chien-Ju Ho}.} \bibinfo{year}{2026}\natexlab{}.
\newblock \showarticletitle{Who Needs What Explanation? How User Traits Affect
  Explanation Effectiveness in {AI}-Assisted Decision-Making}. In
  \bibinfo{booktitle}{\emph{Proceedings of the 31st International Conference on
  Intelligent User Interfaces}} \emph{(\bibinfo{series}{IUI '26})}.
  \bibinfo{publisher}{Association for Computing Machinery},
  \bibinfo{pages}{1984--2003}.
\newblock
\urldef\tempurl%
\url{https://doi.org/10.1145/3742413.3789089}
\showDOI{\tempurl}


\bibitem[Gao et~al\mbox{.}(2023)]%
        {gao2023}
\bibfield{author}{\bibinfo{person}{Jie Gao}, \bibinfo{person}{Junming Cao},
  \bibinfo{person}{Shunyi Yeo}, \bibinfo{person}{Kenny Tsu~Wei Choo},
  \bibinfo{person}{Zheng Zhang}, \bibinfo{person}{Toby Jia-Jun Li},
  \bibinfo{person}{Shengdong Zhao}, {and} \bibinfo{person}{Simon~Tangi
  Perrault}.} \bibinfo{year}{2023}\natexlab{}.
\newblock \bibinfo{title}{Impact of {Human-AI} Interaction on User Trust and
  Reliance in {AI}-Assisted Qualitative Coding}.
\newblock \bibinfo{howpublished}{arXiv preprint arXiv:2309.13858}.
\newblock
\urldef\tempurl%
\url{https://doi.org/10.48550/arXiv.2309.13858}
\showDOI{\tempurl}


\bibitem[Grootendorst(2022)]%
        {grootendorst2022bertopic}
\bibfield{author}{\bibinfo{person}{Maarten Grootendorst}.}
  \bibinfo{year}{2022}\natexlab{}.
\newblock \showarticletitle{BERTopic: Neural topic modeling with a class-based
  TF-IDF procedure}.
\newblock \bibinfo{journal}{\emph{arXiv preprint arXiv:2203.05794}}
  (\bibinfo{year}{2022}).
\newblock
\urldef\tempurl%
\url{https://doi.org/10.48550/arXiv.2203.05794}
\showDOI{\tempurl}


\bibitem[Guest et~al\mbox{.}(2012)]%
        {Guest2012AppliedThematic}
\bibfield{author}{\bibinfo{person}{Greg Guest}, \bibinfo{person}{Kathleen~M.
  MacQueen}, {and} \bibinfo{person}{Emily~E. Namey}.}
  \bibinfo{year}{2012}\natexlab{}.
\newblock \bibinfo{booktitle}{\emph{Applied Thematic Analysis}}.
\newblock \bibinfo{publisher}{SAGE Publications, Inc.},
  \bibinfo{address}{Thousand Oaks, CA}.
\newblock
\urldef\tempurl%
\url{https://doi.org/10.4135/9781483384436}
\showDOI{\tempurl}


\bibitem[Guo et~al\mbox{.}(2022)]%
        {guo2022building}
\bibfield{author}{\bibinfo{person}{Lijie Guo}, \bibinfo{person}{Elizabeth~M.
  Daly}, \bibinfo{person}{Oznur Alkan}, \bibinfo{person}{Massimiliano
  Mattetti}, \bibinfo{person}{Owen Cornec}, {and} \bibinfo{person}{Bart~P.
  Knijnenburg}.} \bibinfo{year}{2022}\natexlab{}.
\newblock \showarticletitle{Building Trust in Interactive Machine Learning via
  User Contributed Interpretable Rules}. In
  \bibinfo{booktitle}{\emph{Proceedings of the 27th International Conference on
  Intelligent User Interfaces}} \emph{(\bibinfo{series}{IUI '22})}.
  \bibinfo{publisher}{Association for Computing Machinery},
  \bibinfo{pages}{537--548}.
\newblock
\urldef\tempurl%
\url{https://doi.org/10.1145/3490099.3511111}
\showDOI{\tempurl}


\bibitem[Harrower and Brewer(2003)]%
        {Harrower2003ColorBrewer}
\bibfield{author}{\bibinfo{person}{Mark Harrower} {and}
  \bibinfo{person}{Cynthia~A. Brewer}.} \bibinfo{year}{2003}\natexlab{}.
\newblock \showarticletitle{ColorBrewer.org: An Online Tool for Selecting
  Colour Schemes for Maps}.
\newblock \bibinfo{journal}{\emph{The Cartographic Journal}}
  \bibinfo{volume}{40}, \bibinfo{number}{1} (\bibinfo{year}{2003}),
  \bibinfo{pages}{27--37}.
\newblock
\urldef\tempurl%
\url{https://doi.org/10.1179/000870403235002042}
\showDOI{\tempurl}


\bibitem[Heer and Shneiderman(2012)]%
        {Heer2012InteractiveDynamics}
\bibfield{author}{\bibinfo{person}{Jeffrey Heer} {and} \bibinfo{person}{Ben
  Shneiderman}.} \bibinfo{year}{2012}\natexlab{}.
\newblock \showarticletitle{Interactive Dynamics for Visual Analysis}.
\newblock \bibinfo{journal}{\emph{Commun. ACM}} \bibinfo{volume}{55},
  \bibinfo{number}{4} (\bibinfo{year}{2012}), \bibinfo{pages}{45--54}.
\newblock
\urldef\tempurl%
\url{https://doi.org/10.1145/2133806.2133821}
\showDOI{\tempurl}


\bibitem[Hoque et~al\mbox{.}(2023)]%
        {hoque2023portrayal}
\bibfield{author}{\bibinfo{person}{Md~Naimul Hoque}, \bibinfo{person}{Bhavya
  Ghai}, \bibinfo{person}{Kari Kraus}, {and} \bibinfo{person}{Niklas
  Elmqvist}.} \bibinfo{year}{2023}\natexlab{}.
\newblock \showarticletitle{Portrayal: Leveraging nlp and visualization for
  analyzing fictional characters}. In \bibinfo{booktitle}{\emph{Proceedings of
  the 2023 ACM Designing Interactive Systems Conference}}.
  \bibinfo{pages}{74--94}.
\newblock
\urldef\tempurl%
\url{https://doi.org/10.1145/3563657.3596000}
\showDOI{\tempurl}


\bibitem[Hullman and Diakopoulos(2011)]%
        {Hullman2011Rhetoric}
\bibfield{author}{\bibinfo{person}{Jessica Hullman} {and}
  \bibinfo{person}{Nicholas Diakopoulos}.} \bibinfo{year}{2011}\natexlab{}.
\newblock \showarticletitle{Visualization Rhetoric: Framing Effects in
  Narrative Visualization}.
\newblock \bibinfo{journal}{\emph{IEEE Transactions on Visualization and
  Computer Graphics}} \bibinfo{volume}{17}, \bibinfo{number}{12}
  (\bibinfo{year}{2011}), \bibinfo{pages}{2231--2240}.
\newblock
\urldef\tempurl%
\url{https://doi.org/10.1109/TVCG.2011.255}
\showDOI{\tempurl}


\bibitem[Janiszewski(1998)]%
        {Janiszewski1998DisplayCharacteristics}
\bibfield{author}{\bibinfo{person}{Chris Janiszewski}.}
  \bibinfo{year}{1998}\natexlab{}.
\newblock \showarticletitle{The Influence of Display Characteristics on Visual
  Exploratory Search Behavior}.
\newblock \bibinfo{journal}{\emph{Journal of Consumer Research}}
  \bibinfo{volume}{25}, \bibinfo{number}{3} (\bibinfo{date}{Dec.}
  \bibinfo{year}{1998}), \bibinfo{pages}{290--301}.
\newblock
\urldef\tempurl%
\url{https://doi.org/10.1086/209540}
\showDOI{\tempurl}


\bibitem[Jiang et~al\mbox{.}(2021)]%
        {jiang2021supporting}
\bibfield{author}{\bibinfo{person}{Jialun~Aaron Jiang},
  \bibinfo{person}{Kandrea Wade}, \bibinfo{person}{Casey Fiesler}, {and}
  \bibinfo{person}{Jed~R. Brubaker}.} \bibinfo{year}{2021}\natexlab{}.
\newblock \showarticletitle{Supporting Serendipity: Opportunities and
  Challenges for Human-AI Collaboration in Qualitative Analysis}.
\newblock \bibinfo{journal}{\emph{Proc. ACM Hum.-Comput. Interact.}}
  \bibinfo{volume}{5}, \bibinfo{number}{CSCW1}, Article \bibinfo{articleno}{94}
  (\bibinfo{date}{April} \bibinfo{year}{2021}), \bibinfo{numpages}{23}~pages.
\newblock
\urldef\tempurl%
\url{https://doi.org/10.1145/3449168}
\showDOI{\tempurl}


\bibitem[Joffe(2011)]%
        {Joffe2011}
\bibfield{author}{\bibinfo{person}{H{\'e}l{\`e}ne Joffe}.}
  \bibinfo{year}{2011}\natexlab{}.
\newblock \showarticletitle{Thematic Analysis}.
\newblock In \bibinfo{booktitle}{\emph{Qualitative Research Methods in Mental
  Health and Psychotherapy: A Guide for Students and Practitioners}},
  \bibfield{editor}{\bibinfo{person}{David Harper} {and}
  \bibinfo{person}{Andrew~R. Thompson}} (Eds.). \bibinfo{publisher}{John Wiley
  \& Sons, Ltd}, \bibinfo{pages}{209--223}.
\newblock
\urldef\tempurl%
\url{https://doi.org/10.1002/9781119973249.ch15}
\showDOI{\tempurl}


\bibitem[Kang et~al\mbox{.}(2023)]%
        {kang2023synergi}
\bibfield{author}{\bibinfo{person}{Hyeonsu~B Kang}, \bibinfo{person}{Tongshuang
  Wu}, \bibinfo{person}{Joseph~Chee Chang}, {and} \bibinfo{person}{Aniket
  Kittur}.} \bibinfo{year}{2023}\natexlab{}.
\newblock \showarticletitle{Synergi: A Mixed-Initiative System for Scholarly
  Synthesis and Sensemaking}. In \bibinfo{booktitle}{\emph{Proceedings of the
  36th Annual ACM Symposium on User Interface Software and Technology}} (San
  Francisco, CA, USA) \emph{(\bibinfo{series}{UIST '23})}.
  \bibinfo{publisher}{Association for Computing Machinery},
  \bibinfo{address}{New York, NY, USA}, Article \bibinfo{articleno}{43},
  \bibinfo{numpages}{19}~pages.
\newblock
\showISBNx{9798400701320}
\urldef\tempurl%
\url{https://doi.org/10.1145/3586183.3606759}
\showDOI{\tempurl}


\bibitem[Kazemitabaar et~al\mbox{.}(2024)]%
        {kazemitabaar2024improving}
\bibfield{author}{\bibinfo{person}{Majeed Kazemitabaar}, \bibinfo{person}{Jack
  Williams}, \bibinfo{person}{Ian Drosos}, \bibinfo{person}{Tovi Grossman},
  \bibinfo{person}{Austin~Zachary Henley}, \bibinfo{person}{Carina Negreanu},
  {and} \bibinfo{person}{Advait Sarkar}.} \bibinfo{year}{2024}\natexlab{}.
\newblock \showarticletitle{Improving Steering and Verification in AI-Assisted
  Data Analysis with Interactive Task Decomposition}. In
  \bibinfo{booktitle}{\emph{Proceedings of the 37th Annual ACM Symposium on
  User Interface Software and Technology}} (Pittsburgh, PA, USA)
  \emph{(\bibinfo{series}{UIST '24})}. \bibinfo{publisher}{Association for
  Computing Machinery}, \bibinfo{address}{New York, NY, USA}, Article
  \bibinfo{articleno}{92}, \bibinfo{numpages}{19}~pages.
\newblock
\showISBNx{9798400706288}
\urldef\tempurl%
\url{https://doi.org/10.1145/3654777.3676345}
\showDOI{\tempurl}


\bibitem[Kim et~al\mbox{.}(2023)]%
        {kim2023papeos}
\bibfield{author}{\bibinfo{person}{Tae~Soo Kim}, \bibinfo{person}{Matt Latzke},
  \bibinfo{person}{Jonathan Bragg}, \bibinfo{person}{Amy~X. Zhang}, {and}
  \bibinfo{person}{Joseph~Chee Chang}.} \bibinfo{year}{2023}\natexlab{}.
\newblock \showarticletitle{Papeos: Augmenting Research Papers with Talk
  Videos}. In \bibinfo{booktitle}{\emph{Proceedings of the 36th Annual ACM
  Symposium on User Interface Software and Technology}} (San Francisco, CA,
  USA) \emph{(\bibinfo{series}{UIST '23})}. \bibinfo{publisher}{Association for
  Computing Machinery}, \bibinfo{address}{New York, NY, USA}, Article
  \bibinfo{articleno}{15}, \bibinfo{numpages}{19}~pages.
\newblock
\showISBNx{9798400701320}
\urldef\tempurl%
\url{https://doi.org/10.1145/3586183.3606770}
\showDOI{\tempurl}


\bibitem[Kirsh(1995)]%
        {kirsh1995intelligent}
\bibfield{author}{\bibinfo{person}{David Kirsh}.}
  \bibinfo{year}{1995}\natexlab{}.
\newblock \showarticletitle{The intelligent use of space}.
\newblock \bibinfo{journal}{\emph{Artificial intelligence}}
  \bibinfo{volume}{73}, \bibinfo{number}{1-2} (\bibinfo{year}{1995}),
  \bibinfo{pages}{31--68}.
\newblock
\urldef\tempurl%
\url{https://doi.org/10.1016/0004-3702(94)00017-U}
\showDOI{\tempurl}


\bibitem[Kirsten et~al\mbox{.}(2026)]%
        {kirsten2025assistanceautonomyresearcher}
\bibfield{author}{\bibinfo{person}{Elisabeth Kirsten},
  \bibinfo{person}{Annalina Buckmann}, \bibinfo{person}{Leona Lassak},
  \bibinfo{person}{Nele Borgert}, \bibinfo{person}{Abraham Mhaidli}, {and}
  \bibinfo{person}{Steffen Becker}.} \bibinfo{year}{2026}\natexlab{}.
\newblock \showarticletitle{From Assistance to Autonomy -- A Researcher Study
  on the Potential of {AI} Support for Qualitative Data Analysis}. In
  \bibinfo{booktitle}{\emph{Proceedings of the 14th Nordic Conference on
  Human-Computer Interaction}}. \bibinfo{publisher}{Association for Computing
  Machinery}, \bibinfo{pages}{1--24}.
\newblock
\urldef\tempurl%
\url{https://doi.org/10.1145/3829807.3829820}
\showDOI{\tempurl}


\bibitem[Kirsten et~al\mbox{.}(2024)]%
        {Kirsten24Decoding}
\bibfield{author}{\bibinfo{person}{Elisabeth Kirsten},
  \bibinfo{person}{Annalina Buckmann}, \bibinfo{person}{Abraham Mhaidli}, {and}
  \bibinfo{person}{Steffen Becker}.} \bibinfo{year}{2024}\natexlab{}.
\newblock \showarticletitle{Decoding Complexity: Exploring Human-AI Concordance
  in Qualitative Coding}.
\newblock \bibinfo{journal}{\emph{arXiv preprint arXiv:2403.06607}}
  (\bibinfo{year}{2024}).
\newblock
\urldef\tempurl%
\url{https://doi.org/10.48550/arXiv.2403.06607}
\showDOI{\tempurl}


\bibitem[Kizilcec(2016)]%
        {kizilcec2016howmuch}
\bibfield{author}{\bibinfo{person}{Ren{\'{e}}~F. Kizilcec}.}
  \bibinfo{year}{2016}\natexlab{}.
\newblock \showarticletitle{How Much Information? Effects of Transparency on
  Trust in an Algorithmic Interface}. In \bibinfo{booktitle}{\emph{Proceedings
  of the 2016 CHI Conference on Human Factors in Computing Systems}}
  \emph{(\bibinfo{series}{CHI '16})}. \bibinfo{publisher}{Association for
  Computing Machinery}, \bibinfo{pages}{2390--2395}.
\newblock
\urldef\tempurl%
\url{https://doi.org/10.1145/2858036.2858402}
\showDOI{\tempurl}


\bibitem[Kong et~al\mbox{.}(2016)]%
        {Kong16Engaze}
\bibfield{author}{\bibinfo{person}{Ha-Kyung Kong}, \bibinfo{person}{John Lee},
  \bibinfo{person}{Jie Ding}, {and} \bibinfo{person}{Karrie Karahalios}.}
  \bibinfo{year}{2016}\natexlab{}.
\newblock \showarticletitle{EnGaze: Designing Behavior Visualizations With and
  for Behavioral Scientists}. In \bibinfo{booktitle}{\emph{Proceedings of the
  2016 ACM Conference on Designing Interactive Systems}}
  \emph{(\bibinfo{series}{DIS '16})}. \bibinfo{pages}{1185--1196}.
\newblock
\urldef\tempurl%
\url{https://doi.org/10.1145/2901790.2901870}
\showDOI{\tempurl}


\bibitem[Kulesza et~al\mbox{.}(2015)]%
        {kulesza2015explanatory}
\bibfield{author}{\bibinfo{person}{Todd Kulesza}, \bibinfo{person}{Margaret
  Burnett}, \bibinfo{person}{Weng-Keen Wong}, {and} \bibinfo{person}{Simone
  Stumpf}.} \bibinfo{year}{2015}\natexlab{}.
\newblock \showarticletitle{Principles of Explanatory Debugging to Personalize
  Interactive Machine Learning}. In \bibinfo{booktitle}{\emph{Proceedings of
  the 20th International Conference on Intelligent User Interfaces}} (Atlanta,
  Georgia, USA) \emph{(\bibinfo{series}{IUI '15})}.
  \bibinfo{publisher}{Association for Computing Machinery},
  \bibinfo{address}{New York, NY, USA}, \bibinfo{pages}{126--137}.
\newblock
\showISBNx{9781450333061}
\urldef\tempurl%
\url{https://doi.org/10.1145/2678025.2701399}
\showDOI{\tempurl}


\bibitem[Lai and Tan(2019)]%
        {lai2019human}
\bibfield{author}{\bibinfo{person}{Vivian Lai} {and} \bibinfo{person}{Chenhao
  Tan}.} \bibinfo{year}{2019}\natexlab{}.
\newblock \showarticletitle{On Human Predictions with Explanations and
  Predictions of Machine Learning Models: A Case Study on Deception Detection}.
  In \bibinfo{booktitle}{\emph{Proceedings of the 2019 Conference on Fairness,
  Accountability, and Transparency}} \emph{(\bibinfo{series}{FAT* '19})}.
  \bibinfo{publisher}{Association for Computing Machinery},
  \bibinfo{pages}{29--38}.
\newblock
\urldef\tempurl%
\url{https://doi.org/10.1145/3287560.3287590}
\showDOI{\tempurl}


\bibitem[Lam(2008)]%
        {lam2008framework}
\bibfield{author}{\bibinfo{person}{Heidi Lam}.}
  \bibinfo{year}{2008}\natexlab{}.
\newblock \showarticletitle{A Framework of Interaction Costs in Information
  Visualization}.
\newblock \bibinfo{journal}{\emph{IEEE Transactions on Visualization and
  Computer Graphics}} \bibinfo{volume}{14}, \bibinfo{number}{6}
  (\bibinfo{year}{2008}), \bibinfo{pages}{1149--1156}.
\newblock
\urldef\tempurl%
\url{https://doi.org/10.1109/TVCG.2008.109}
\showDOI{\tempurl}


\bibitem[Lee et~al\mbox{.}(2019)]%
        {lee2019vispilot}
\bibfield{author}{\bibinfo{person}{Doris Jung-Lin Lee}, \bibinfo{person}{Himel
  Dev}, \bibinfo{person}{Huizi Hu}, \bibinfo{person}{Hazem Elmeleegy}, {and}
  \bibinfo{person}{Aditya Parameswaran}.} \bibinfo{year}{2019}\natexlab{}.
\newblock \showarticletitle{Avoiding Drill-Down Fallacies with {VisPilot}:
  Assisted Exploration of Data Subsets}. In
  \bibinfo{booktitle}{\emph{Proceedings of the 24th International Conference on
  Intelligent User Interfaces}} (Marina del Rey, California)
  \emph{(\bibinfo{series}{IUI '19})}. \bibinfo{publisher}{Association for
  Computing Machinery}, \bibinfo{address}{New York, NY, USA},
  \bibinfo{pages}{186--196}.
\newblock
\showISBNx{9781450362726}
\urldef\tempurl%
\url{https://doi.org/10.1145/3301275.3302307}
\showDOI{\tempurl}


\bibitem[Lee et~al\mbox{.}(2016)]%
        {Lee16Plexlines}
\bibfield{author}{\bibinfo{person}{John Lee}, \bibinfo{person}{Ha-Kyung Kong},
  \bibinfo{person}{Sanny Lin}, {and} \bibinfo{person}{Karrie Karahalios}.}
  \bibinfo{year}{2016}\natexlab{}.
\newblock \showarticletitle{Plexlines: Tracking Socio-communicative Behaviors
  Using Timeline Visualizations}. In \bibinfo{booktitle}{\emph{AMIA Annual
  Symposium Proceedings}}, Vol.~\bibinfo{volume}{2016}.
  \bibinfo{publisher}{American Medical Informatics Association},
  \bibinfo{pages}{1890--1899}.
\newblock


\bibitem[Lee and See(2004)]%
        {LeeSee2004}
\bibfield{author}{\bibinfo{person}{John~D. Lee} {and}
  \bibinfo{person}{Katrina~A. See}.} \bibinfo{year}{2004}\natexlab{}.
\newblock \showarticletitle{Trust in Automation: Designing for Appropriate
  Reliance}.
\newblock \bibinfo{journal}{\emph{Human Factors: The Journal of the Human
  Factors and Ergonomics Society}} \bibinfo{volume}{46}, \bibinfo{number}{1}
  (\bibinfo{year}{2004}), \bibinfo{pages}{50--80}.
\newblock
\urldef\tempurl%
\url{https://doi.org/10.1518/hfes.46.1.50_30392}
\showDOI{\tempurl}


\bibitem[Marathe and Toyama(2018)]%
        {marathe2018semi}
\bibfield{author}{\bibinfo{person}{Megh Marathe} {and} \bibinfo{person}{Kentaro
  Toyama}.} \bibinfo{year}{2018}\natexlab{}.
\newblock \showarticletitle{Semi-automated Coding for Qualitative Research: A
  User-Centered Inquiry and Initial Prototypes}. In
  \bibinfo{booktitle}{\emph{Proceedings of the Conference on Human Factors in
  Computing Systems (CHI'18)}}. \bibinfo{publisher}{ACM}, \bibinfo{address}{New
  York, NY, USA}, \bibinfo{pages}{1--12}.
\newblock
\urldef\tempurl%
\url{https://doi.org/10.1145/3173574.3173922}
\showDOI{\tempurl}


\bibitem[Maxwell(2010)]%
        {Maxwell2010UsingNumbers}
\bibfield{author}{\bibinfo{person}{Joseph~A. Maxwell}.}
  \bibinfo{year}{2010}\natexlab{}.
\newblock \showarticletitle{Using Numbers in Qualitative Research}.
\newblock \bibinfo{journal}{\emph{Qualitative Inquiry}} \bibinfo{volume}{16},
  \bibinfo{number}{6} (\bibinfo{year}{2010}), \bibinfo{pages}{475--482}.
\newblock
\urldef\tempurl%
\url{https://doi.org/10.1177/1077800410364740}
\showDOI{\tempurl}


\bibitem[Mikolov et~al\mbox{.}(2013a)]%
        {Mikolov13Efficient}
\bibfield{author}{\bibinfo{person}{Tomas Mikolov}, \bibinfo{person}{Kai Chen},
  \bibinfo{person}{Greg Corrado}, {and} \bibinfo{person}{Jeffrey Dean}.}
  \bibinfo{year}{2013}\natexlab{a}.
\newblock \showarticletitle{Efficient Estimation of Word Representations in
  Vector Space}. In \bibinfo{booktitle}{\emph{Proceedings of the International
  Conference on Learning Representations (ICLR) Workshop Track}}.
\newblock


\bibitem[Mikolov et~al\mbox{.}(2013b)]%
        {Mikolov13Distributed}
\bibfield{author}{\bibinfo{person}{Tomas Mikolov}, \bibinfo{person}{Ilya
  Sutskever}, \bibinfo{person}{Kai Chen}, \bibinfo{person}{Greg~S Corrado},
  {and} \bibinfo{person}{Jeff Dean}.} \bibinfo{year}{2013}\natexlab{b}.
\newblock \showarticletitle{Distributed Representations of Words and Phrases
  and their Compositionality}. In \bibinfo{booktitle}{\emph{Advances in Neural
  Information Processing Systems 26 (NIPS 2013)}}. \bibinfo{pages}{3111--3119}.
\newblock


\bibitem[Miles et~al\mbox{.}(2019)]%
        {miles2019qualitative}
\bibfield{author}{\bibinfo{person}{Matthew~B Miles}, \bibinfo{person}{A~Michael
  Huberman}, {and} \bibinfo{person}{Johnny Salda{\~n}a}.}
  \bibinfo{year}{2019}\natexlab{}.
\newblock \bibinfo{booktitle}{\emph{Qualitative data analysis: A methods
  sourcebook} (\bibinfo{edition}{4} ed.)}.
\newblock \bibinfo{publisher}{Sage publications}.
\newblock


\bibitem[Miller(1956)]%
        {miller1956magical}
\bibfield{author}{\bibinfo{person}{George~A. Miller}.}
  \bibinfo{year}{1956}\natexlab{}.
\newblock \showarticletitle{The Magical Number Seven, Plus or Minus Two: Some
  Limits on Our Capacity for Processing Information}.
\newblock \bibinfo{journal}{\emph{Psychological Review}} \bibinfo{volume}{63},
  \bibinfo{number}{2} (\bibinfo{year}{1956}), \bibinfo{pages}{81--97}.
\newblock
\urldef\tempurl%
\url{https://doi.org/10.1037/h0043158}
\showDOI{\tempurl}


\bibitem[Morgan(2023)]%
        {morgan2023exploring}
\bibfield{author}{\bibinfo{person}{David~L. Morgan}.}
  \bibinfo{year}{2023}\natexlab{}.
\newblock \showarticletitle{Exploring the Use of Artificial Intelligence for
  Qualitative Data Analysis: The Case of ChatGPT}.
\newblock \bibinfo{journal}{\emph{International Journal of Qualitative
  Methods}}  \bibinfo{volume}{22} (\bibinfo{year}{2023}).
\newblock
\urldef\tempurl%
\url{https://doi.org/10.1177/16094069231211248}
\showDOI{\tempurl}
\newblock
\shownote{Article ID: 16094069231211248}.


\bibitem[Mosqueira-Rey et~al\mbox{.}(2023)]%
        {mosqueira2023human}
\bibfield{author}{\bibinfo{person}{Eduardo Mosqueira-Rey},
  \bibinfo{person}{Elena Hern{\'a}ndez-Pereira}, \bibinfo{person}{David
  Alonso-R{\'i}os}, \bibinfo{person}{Jos{\'e} Bobes-Bascar{\'a}n}, {and}
  \bibinfo{person}{{\'A}ngel Fern{\'a}ndez-Leal}.}
  \bibinfo{year}{2023}\natexlab{}.
\newblock \showarticletitle{Human-in-the-loop machine learning: A state of the
  art}.
\newblock \bibinfo{journal}{\emph{Artificial Intelligence Review}}
  \bibinfo{volume}{56}, \bibinfo{number}{4} (\bibinfo{year}{2023}),
  \bibinfo{pages}{3005--3054}.
\newblock
\urldef\tempurl%
\url{https://doi.org/10.1007/s10462-022-10246-w}
\showDOI{\tempurl}


\bibitem[Nguyen et~al\mbox{.}(2021b)]%
        {nguyen2021interactive}
\bibfield{author}{\bibinfo{person}{H.~N. Nguyen}, \bibinfo{person}{C.~M.
  Trujillo}, \bibinfo{person}{K. Wee}, {and} \bibinfo{person}{K.~A. Bowe}.}
  \bibinfo{year}{2021}\natexlab{b}.
\newblock \showarticletitle{Interactive Qualitative Data Visualization for
  Educational Assessment}. In \bibinfo{booktitle}{\emph{The 12th International
  Conference on Advances in Information Technology}}. \bibinfo{pages}{1--9}.
\newblock
\urldef\tempurl%
\url{https://doi.org/10.1145/3468784.3469851}
\showDOI{\tempurl}


\bibitem[Nguyen et~al\mbox{.}(2021a)]%
        {Nguyen2021VizPitfalls}
\bibfield{author}{\bibinfo{person}{V.~T. Nguyen}, \bibinfo{person}{K. Jung},
  {and} \bibinfo{person}{V. Gupta}.} \bibinfo{year}{2021}\natexlab{a}.
\newblock \showarticletitle{Examining data visualization pitfalls in scientific
  publications}.
\newblock \bibinfo{journal}{\emph{Visual Computing for Industry, Biomedicine,
  and Art}} \bibinfo{volume}{4}, \bibinfo{number}{1}, Article
  \bibinfo{articleno}{27} (\bibinfo{year}{2021}), \bibinfo{numpages}{15}~pages.
\newblock
\urldef\tempurl%
\url{https://doi.org/10.1186/s42492-021-00092-y}
\showDOI{\tempurl}


\bibitem[O'Kane(2020)]%
        {o2020demystifying}
\bibfield{author}{\bibinfo{person}{Paula O'Kane}.}
  \bibinfo{year}{2020}\natexlab{}.
\newblock \showarticletitle{Demystifying CAQDAS: A series of dilemmas}.
\newblock In \bibinfo{booktitle}{\emph{Advancing methodological thought and
  practice}}. Vol.~\bibinfo{volume}{12}. \bibinfo{publisher}{Emerald Publishing
  Limited}, \bibinfo{pages}{133--152}.
\newblock
\urldef\tempurl%
\url{https://doi.org/10.1108/S1479-838720200000012020}
\showDOI{\tempurl}


\bibitem[Oliveira et~al\mbox{.}(2015)]%
        {oliveira2015thematic}
\bibfield{author}{\bibinfo{person}{M. Oliveira}, \bibinfo{person}{C.~C.
  Bitencourt}, \bibinfo{person}{A.~C. M. Z.~dos Santos}, {and}
  \bibinfo{person}{E.~K. Teixeira}.} \bibinfo{year}{2015}\natexlab{}.
\newblock \showarticletitle{Thematic Content Analysis: Is There a Difference
  Between the Support Provided by the MAXQDA{\textregistered} and
  NVivo{\textregistered} Software Packages?}
\newblock \bibinfo{journal}{\emph{Revista De Administração Da UFSM}}
  \bibinfo{volume}{9}, \bibinfo{number}{1} (\bibinfo{year}{2015}),
  \bibinfo{pages}{72--82}.
\newblock
\urldef\tempurl%
\url{https://doi.org/10.5902/1983465911213}
\showDOI{\tempurl}


\bibitem[Palea et~al\mbox{.}(2024)]%
        {palea2024annota}
\bibfield{author}{\bibinfo{person}{Dustin Palea}, \bibinfo{person}{Giridhar
  Vadhul}, {and} \bibinfo{person}{David~T. Lee}.}
  \bibinfo{year}{2024}\natexlab{}.
\newblock \showarticletitle{Annota: Peer-based {AI} Hints Towards Learning
  Qualitative Coding at Scale}. In \bibinfo{booktitle}{\emph{Proceedings of the
  29th International Conference on Intelligent User Interfaces}}
  \emph{(\bibinfo{series}{IUI '24})}. \bibinfo{publisher}{Association for
  Computing Machinery}, \bibinfo{pages}{455--470}.
\newblock
\urldef\tempurl%
\url{https://doi.org/10.1145/3640543.3645168}
\showDOI{\tempurl}


\bibitem[Pandey et~al\mbox{.}(2014)]%
        {Pandey2014Persuasion}
\bibfield{author}{\bibinfo{person}{Anshul~Vikram Pandey},
  \bibinfo{person}{Anjali Manivannan}, \bibinfo{person}{Oded Nov},
  \bibinfo{person}{Margaret Satterthwaite}, {and} \bibinfo{person}{Enrico
  Bertini}.} \bibinfo{year}{2014}\natexlab{}.
\newblock \showarticletitle{The Persuasive Power of Data Visualization}.
\newblock \bibinfo{journal}{\emph{IEEE Transactions on Visualization and
  Computer Graphics}} \bibinfo{volume}{20}, \bibinfo{number}{12}
  (\bibinfo{year}{2014}), \bibinfo{pages}{2211--2220}.
\newblock
\urldef\tempurl%
\url{https://doi.org/10.1109/TVCG.2014.2346419}
\showDOI{\tempurl}


\bibitem[Paulus et~al\mbox{.}(2014)]%
        {paulus2014digital}
\bibfield{author}{\bibinfo{person}{Trena~M Paulus},
  \bibinfo{person}{Jessica~Nina Lester}, {and} \bibinfo{person}{Paul
  Dempster}.} \bibinfo{year}{2014}\natexlab{}.
\newblock \bibinfo{booktitle}{\emph{Digital tools for qualitative research}}.
\newblock \bibinfo{publisher}{Sage Publications}.
\newblock
\urldef\tempurl%
\url{https://doi.org/10.4135/9781473957671}
\showDOI{\tempurl}


\bibitem[Pfeiffer et~al\mbox{.}(2014)]%
        {Pfeiffer2014MobileEyeTracking}
\bibfield{author}{\bibinfo{person}{Jella Pfeiffer}, \bibinfo{person}{Martin
  Mei{\ss}ner}, \bibinfo{person}{Jascha Prosiegel}, {and}
  \bibinfo{person}{Thies Pfeiffer}.} \bibinfo{year}{2014}\natexlab{}.
\newblock \showarticletitle{Classification of Goal-Directed Search and
  Exploratory Search Using Mobile Eye-Tracking}. In
  \bibinfo{booktitle}{\emph{Building a Better World through Information
  Systems: Proceedings of the 35th International Conference on Information
  Systems (ICIS 2014)}} (2014-12-14/2014-12-17), Vol.~\bibinfo{volume}{6}.
  \bibinfo{publisher}{Curran}, \bibinfo{address}{Auckland, New Zealand},
  \bibinfo{pages}{4442--4455}.
\newblock
\showISBNx{978-1-63439-694-3}
\urldef\tempurl%
\url{https://aisel.aisnet.org/icis2014/proceedings/GeneralIS/21/}
\showURL{%
\tempurl}


\bibitem[Pirolli and Card(2005)]%
        {pirolli2005sensemaking}
\bibfield{author}{\bibinfo{person}{Peter Pirolli} {and} \bibinfo{person}{Stuart
  Card}.} \bibinfo{year}{2005}\natexlab{}.
\newblock \showarticletitle{The sensemaking process and leverage points for
  analyst technology as identified through cognitive task analysis}. In
  \bibinfo{booktitle}{\emph{Proceedings of International Conference on
  Intelligence Analysis}}, Vol.~\bibinfo{volume}{5}. McLean, VA, USA,
  \bibinfo{pages}{2--4}.
\newblock


\bibitem[Poursabzi-Sangdeh et~al\mbox{.}(2021)]%
        {poursabzisangdeh2021manipulating}
\bibfield{author}{\bibinfo{person}{Forough Poursabzi-Sangdeh},
  \bibinfo{person}{Daniel~G. Goldstein}, \bibinfo{person}{Jake~M. Hofman},
  \bibinfo{person}{Jennifer~Wortman Vaughan}, {and} \bibinfo{person}{Hanna
  Wallach}.} \bibinfo{year}{2021}\natexlab{}.
\newblock \showarticletitle{Manipulating and Measuring Model Interpretability}.
  In \bibinfo{booktitle}{\emph{Proceedings of the 2021 CHI Conference on Human
  Factors in Computing Systems}} \emph{(\bibinfo{series}{CHI '21})}.
  \bibinfo{publisher}{Association for Computing Machinery}, Article
  \bibinfo{articleno}{237}, \bibinfo{numpages}{52}~pages.
\newblock
\urldef\tempurl%
\url{https://doi.org/10.1145/3411764.3445315}
\showDOI{\tempurl}


\bibitem[Puranik et~al\mbox{.}(2026)]%
        {puranik2025assistant}
\bibfield{author}{\bibinfo{person}{Anoushka~Jagadeesh Puranik},
  \bibinfo{person}{Ester Chen}, \bibinfo{person}{Roshan Peiris}, {and}
  \bibinfo{person}{Ha-Kyung~Hidy Kong}.} \bibinfo{year}{2026}\natexlab{}.
\newblock \showarticletitle{Not a Collaborator or a Supervisor, but an
  Assistant: Striking the Balance Between Efficiency and Ownership in
  {AI}-incorporated Qualitative Data Analysis}.
\newblock \bibinfo{journal}{\emph{Proceedings of the ACM on Human-Computer
  Interaction}} \bibinfo{volume}{10}, \bibinfo{number}{6} (\bibinfo{date}{Oct.}
  \bibinfo{year}{2026}), \bibinfo{pages}{1--25}.
\newblock
\urldef\tempurl%
\url{https://doi.org/10.1145/3816977}
\showDOI{\tempurl}


\bibitem[Rasheed et~al\mbox{.}(2024)]%
        {rasheed2024can}
\bibfield{author}{\bibinfo{person}{Zeeshan Rasheed}, \bibinfo{person}{Muhammad
  Waseem}, \bibinfo{person}{Aakash Ahmad}, \bibinfo{person}{Kai-Kristian
  Kemell}, \bibinfo{person}{Xiaofeng Wang}, \bibinfo{person}{Anh Nguyen-Duc},
  {and} \bibinfo{person}{Pekka Abrahamsson}.} \bibinfo{year}{2024}\natexlab{}.
\newblock \showarticletitle{Can large language models serve as data analysts? a
  multi-agent assisted approach for qualitative data analysis}.
\newblock \bibinfo{journal}{\emph{arXiv preprint arXiv:2402.01386}}
  (\bibinfo{year}{2024}).
\newblock
\urldef\tempurl%
\url{https://doi.org/10.48550/arXiv.2402.01386}
\showDOI{\tempurl}


\bibitem[Rietz and Maedche(2021)]%
        {rietz2021cody}
\bibfield{author}{\bibinfo{person}{Tim Rietz} {and} \bibinfo{person}{Alexander
  Maedche}.} \bibinfo{year}{2021}\natexlab{}.
\newblock \showarticletitle{Cody: An AI-Based System to Semi-Automate Coding
  for Qualitative Research}. In \bibinfo{booktitle}{\emph{Proceedings of the
  2021 CHI Conference on Human Factors in Computing Systems (CHI '21)}}.
  \bibinfo{publisher}{Association for Computing Machinery},
  \bibinfo{address}{New York, NY, USA}, \bibinfo{pages}{Article 394, 1–14}.
\newblock
\urldef\tempurl%
\url{https://doi.org/10.1145/3411764.3445591}
\showDOI{\tempurl}


\bibitem[Roberts(2007)]%
        {Roberts2007CMV}
\bibfield{author}{\bibinfo{person}{Jonathan~C. Roberts}.}
  \bibinfo{year}{2007}\natexlab{}.
\newblock \showarticletitle{State of the Art: Coordinated \& Multiple Views in
  Exploratory Visualization}. In \bibinfo{booktitle}{\emph{Proceedings of the
  Fifth International Conference on Coordinated and Multiple Views in
  Exploratory Visualization}} \emph{(\bibinfo{series}{CMV '07})}.
  \bibinfo{publisher}{IEEE Computer Society}, \bibinfo{address}{USA},
  \bibinfo{pages}{61–71}.
\newblock
\showISBNx{0769529038}
\urldef\tempurl%
\url{https://doi.org/10.1109/CMV.2007.20}
\showDOI{\tempurl}


\bibitem[Rush(2014)]%
        {Rush2014Transana}
\bibfield{author}{\bibinfo{person}{S.~Craig Rush}.}
  \bibinfo{year}{2014}\natexlab{}.
\newblock \showarticletitle{Transana: qualitative analysis software for video
  and audio}.
\newblock \bibinfo{journal}{\emph{Educational Psychology in Practice}}
  \bibinfo{volume}{30}, \bibinfo{number}{2} (\bibinfo{year}{2014}),
  \bibinfo{pages}{213--214}.
\newblock
\urldef\tempurl%
\url{https://doi.org/10.1080/02667363.2014.903587}
\showDOI{\tempurl}


\bibitem[Salda{\~n}a(2021)]%
        {Saldana2021CodingManual}
\bibfield{author}{\bibinfo{person}{Johnny Salda{\~n}a}.}
  \bibinfo{year}{2021}\natexlab{}.
\newblock \bibinfo{booktitle}{\emph{The Coding Manual for Qualitative
  Researchers} (\bibinfo{edition}{4} ed.)}.
\newblock \bibinfo{publisher}{SAGE Publications Ltd}, \bibinfo{address}{London,
  UK}.
\newblock


\bibitem[Sandelowski(2001)]%
        {Sandelowski2001DontCount}
\bibfield{author}{\bibinfo{person}{Margarete Sandelowski}.}
  \bibinfo{year}{2001}\natexlab{}.
\newblock \showarticletitle{Real qualitative researchers do not count: the use
  of numbers in qualitative research}.
\newblock \bibinfo{journal}{\emph{Research in Nursing \& Health}}
  \bibinfo{volume}{24}, \bibinfo{number}{3} (\bibinfo{year}{2001}),
  \bibinfo{pages}{230--240}.
\newblock
\urldef\tempurl%
\url{https://doi.org/10.1002/nur.1025}
\showDOI{\tempurl}


\bibitem[Scaife and Rogers(1996)]%
        {scaife1996external}
\bibfield{author}{\bibinfo{person}{Mike Scaife} {and} \bibinfo{person}{Yvonne
  Rogers}.} \bibinfo{year}{1996}\natexlab{}.
\newblock \showarticletitle{External cognition: how do graphical
  representations work?}
\newblock \bibinfo{journal}{\emph{International Journal of Human-Computer
  Studies}} \bibinfo{volume}{45}, \bibinfo{number}{2} (\bibinfo{year}{1996}),
  \bibinfo{pages}{185--213}.
\newblock
\urldef\tempurl%
\url{https://doi.org/10.1006/ijhc.1996.0048}
\showDOI{\tempurl}


\bibitem[Schor et~al\mbox{.}(2022)]%
        {schor2022making}
\bibfield{author}{\bibinfo{person}{Bianca~G Schor}, \bibinfo{person}{Jatinder
  Singh}, {and} \bibinfo{person}{Alan Blackwell}.}
  \bibinfo{year}{2022}\natexlab{}.
\newblock \showarticletitle{Making algorithmic systems more meaningfully
  transparent for users through visualisation}. In
  \bibinfo{booktitle}{\emph{Companion Publication of the 2022 ACM Designing
  Interactive Systems Conference}}. \bibinfo{pages}{18--20}.
\newblock
\urldef\tempurl%
\url{https://doi.org/10.1145/3532107.3532875}
\showDOI{\tempurl}


\bibitem[Segel and Heer(2010)]%
        {Segel2010NarrativeViz}
\bibfield{author}{\bibinfo{person}{Edward Segel} {and} \bibinfo{person}{Jeffrey
  Heer}.} \bibinfo{year}{2010}\natexlab{}.
\newblock \showarticletitle{Narrative Visualization: Telling Stories with
  Data}.
\newblock \bibinfo{journal}{\emph{IEEE Transactions on Visualization and
  Computer Graphics}} \bibinfo{volume}{16}, \bibinfo{number}{6}
  (\bibinfo{year}{2010}), \bibinfo{pages}{1139--1148}.
\newblock
\urldef\tempurl%
\url{https://doi.org/10.1109/TVCG.2010.179}
\showDOI{\tempurl}


\bibitem[Shneiderman(1996)]%
        {Shneiderman1996EyesHaveIt}
\bibfield{author}{\bibinfo{person}{B. Shneiderman}.}
  \bibinfo{year}{1996}\natexlab{}.
\newblock \showarticletitle{The eyes have it: a task by data type taxonomy for
  information visualizations}. In \bibinfo{booktitle}{\emph{Proceedings 1996
  IEEE Symposium on Visual Languages}}. \bibinfo{pages}{336--343}.
\newblock
\urldef\tempurl%
\url{https://doi.org/10.1109/VL.1996.545307}
\showDOI{\tempurl}


\bibitem[Springer and Whittaker(2020)]%
        {springer2020progressive}
\bibfield{author}{\bibinfo{person}{Aaron Springer} {and} \bibinfo{person}{Steve
  Whittaker}.} \bibinfo{year}{2020}\natexlab{}.
\newblock \showarticletitle{Progressive Disclosure: When, Why, and How Do Users
  Want Algorithmic Transparency Information?}
\newblock \bibinfo{journal}{\emph{ACM Transactions on Interactive Intelligent
  Systems}} \bibinfo{volume}{10}, \bibinfo{number}{4}, Article
  \bibinfo{articleno}{29} (\bibinfo{year}{2020}), \bibinfo{numpages}{32}~pages.
\newblock
\urldef\tempurl%
\url{https://doi.org/10.1145/3374218}
\showDOI{\tempurl}


\bibitem[Star and Griesemer(1989)]%
        {Star1989BoundaryObjects}
\bibfield{author}{\bibinfo{person}{Susan~Leigh Star} {and}
  \bibinfo{person}{James~R. Griesemer}.} \bibinfo{year}{1989}\natexlab{}.
\newblock \showarticletitle{Institutional Ecology, ``Translations'' and
  Boundary Objects: Amateurs and Professionals in Berkeley's Museum of
  Vertebrate Zoology, 1907--39}.
\newblock \bibinfo{journal}{\emph{Social Studies of Science}}
  \bibinfo{volume}{19}, \bibinfo{number}{3} (\bibinfo{year}{1989}),
  \bibinfo{pages}{387--420}.
\newblock
\urldef\tempurl%
\url{https://doi.org/10.1177/030631289019003001}
\showDOI{\tempurl}


\bibitem[Suh et~al\mbox{.}(2023)]%
        {suh2023sensecape}
\bibfield{author}{\bibinfo{person}{Sangho Suh}, \bibinfo{person}{Bryan Min},
  \bibinfo{person}{Srishti Palani}, {and} \bibinfo{person}{Haijun Xia}.}
  \bibinfo{year}{2023}\natexlab{}.
\newblock \showarticletitle{Sensecape: Enabling Multilevel Exploration and
  Sensemaking with Large Language Models}. In
  \bibinfo{booktitle}{\emph{Proceedings of the 36th Annual ACM Symposium on
  User Interface Software and Technology}} (San Francisco, CA, USA)
  \emph{(\bibinfo{series}{UIST '23})}. \bibinfo{publisher}{Association for
  Computing Machinery}, \bibinfo{address}{New York, NY, USA}, Article
  \bibinfo{articleno}{1}, \bibinfo{numpages}{18}~pages.
\newblock
\urldef\tempurl%
\url{https://doi.org/10.1145/3586183.3606756}
\showDOI{\tempurl}


\bibitem[Sun et~al\mbox{.}(2024)]%
        {sun2024hallucination}
\bibfield{author}{\bibinfo{person}{Yujie Sun}, \bibinfo{person}{Dongfang
  Sheng}, \bibinfo{person}{Zihan Zhou}, {and} \bibinfo{person}{Yifei Wu}.}
  \bibinfo{year}{2024}\natexlab{}.
\newblock \showarticletitle{{AI} hallucination: towards a comprehensive
  classification of distorted information in artificial intelligence-generated
  content}.
\newblock \bibinfo{journal}{\emph{Humanities and Social Sciences
  Communications}}  \bibinfo{volume}{11}, Article \bibinfo{articleno}{1278}
  (\bibinfo{date}{Sept.} \bibinfo{year}{2024}).
\newblock
\urldef\tempurl%
\url{https://doi.org/10.1057/s41599-024-03811-x}
\showDOI{\tempurl}


\bibitem[Tacchetti(2018)]%
        {ELANGuide2018}
\bibfield{author}{\bibinfo{person}{Maddalena Tacchetti}.}
  \bibinfo{year}{2018}\natexlab{}.
\newblock \bibinfo{booktitle}{\emph{User Guide for ELAN Linguistic Annotator
  (Version 5.0.0)}}.
\newblock The Language Archive, Max Planck Institute for Psycholinguistics,
  Nijmegen, The Netherlands.
\newblock
\urldef\tempurl%
\url{https://www.mpi.nl/corpus/manuals/manual-elan_ug.pdf}
\showURL{%
\tempurl}
\newblock
\shownote{Last updated 2018-12-05}.


\bibitem[Tenney et~al\mbox{.}(2020)]%
        {tenney2020lit}
\bibfield{author}{\bibinfo{person}{Ian Tenney}, \bibinfo{person}{James Wexler},
  \bibinfo{person}{Jasmijn Bastings}, \bibinfo{person}{Tolga Bolukbasi},
  \bibinfo{person}{Andy Coenen}, \bibinfo{person}{Sebastian Gehrmann},
  \bibinfo{person}{Ellen Jiang}, \bibinfo{person}{Mahima Pushkarna},
  \bibinfo{person}{Carey Radebaugh}, \bibinfo{person}{Emily Reif}, {and}
  \bibinfo{person}{Ann Yuan}.} \bibinfo{year}{2020}\natexlab{}.
\newblock \showarticletitle{The Language Interpretability Tool: Extensible,
  Interactive Visualizations and Analysis for {NLP} Models}. In
  \bibinfo{booktitle}{\emph{Proceedings of the 2020 Conference on Empirical
  Methods in Natural Language Processing: System Demonstrations}}.
  \bibinfo{pages}{107--118}.
\newblock
\urldef\tempurl%
\url{https://doi.org/10.18653/v1/2020.emnlp-demos.15}
\showDOI{\tempurl}


\bibitem[Tracy(2010)]%
        {Tracy2010BigTent}
\bibfield{author}{\bibinfo{person}{Sarah~J. Tracy}.}
  \bibinfo{year}{2010}\natexlab{}.
\newblock \showarticletitle{Qualitative Quality: Eight {``Big-Tent''} Criteria
  for Excellent Qualitative Research}.
\newblock \bibinfo{journal}{\emph{Qualitative Inquiry}} \bibinfo{volume}{16},
  \bibinfo{number}{10} (\bibinfo{year}{2010}), \bibinfo{pages}{837--851}.
\newblock
\urldef\tempurl%
\url{https://doi.org/10.1177/1077800410383121}
\showDOI{\tempurl}


\bibitem[{VERBI Software GmbH}(2024)]%
        {MAXQDA_SyncTranscript}
\bibfield{author}{\bibinfo{person}{{VERBI Software GmbH}}.}
  \bibinfo{year}{2024}\natexlab{}.
\newblock \bibinfo{booktitle}{\emph{Play Transcript and Recording
  Synchronously}}.
\newblock MAXQDA 24 Manual.
\newblock
\urldef\tempurl%
\url{https://www.maxqda.com/download/manuals/MAX24-Online-Manual-Complete-EN.pdf}
\showURL{%
\tempurl}


\bibitem[Wallace et~al\mbox{.}(2019)]%
        {wallace2019allennlpinterpret}
\bibfield{author}{\bibinfo{person}{Eric Wallace}, \bibinfo{person}{Jens Tuyls},
  \bibinfo{person}{Junlin Wang}, \bibinfo{person}{Sanjay Subramanian},
  \bibinfo{person}{Matt Gardner}, {and} \bibinfo{person}{Sameer Singh}.}
  \bibinfo{year}{2019}\natexlab{}.
\newblock \showarticletitle{{AllenNLP} Interpret: A Framework for Explaining
  Predictions of {NLP} Models}. In \bibinfo{booktitle}{\emph{Proceedings of the
  2019 Conference on Empirical Methods in Natural Language Processing and the
  9th International Joint Conference on Natural Language Processing
  ({EMNLP-IJCNLP}): System Demonstrations}}. \bibinfo{publisher}{Association
  for Computational Linguistics}, \bibinfo{address}{Hong Kong, China},
  \bibinfo{pages}{7--12}.
\newblock
\urldef\tempurl%
\url{https://doi.org/10.18653/v1/D19-3002}
\showDOI{\tempurl}


\bibitem[Wang et~al\mbox{.}(2018)]%
        {wang2018easel}
\bibfield{author}{\bibinfo{person}{Isaac Wang}, \bibinfo{person}{Pradyumna
  Narayana}, \bibinfo{person}{Jesse Smith}, \bibinfo{person}{Bruce Draper},
  \bibinfo{person}{Ross Beveridge}, {and} \bibinfo{person}{Jaime Ruiz}.}
  \bibinfo{year}{2018}\natexlab{}.
\newblock \showarticletitle{{EASEL}: Easy Automatic Segmentation Event
  Labeler}. In \bibinfo{booktitle}{\emph{Proceedings of the 23rd International
  Conference on Intelligent User Interfaces}} (Tokyo, Japan)
  \emph{(\bibinfo{series}{IUI '18})}. \bibinfo{publisher}{Association for
  Computing Machinery}, \bibinfo{address}{New York, NY, USA},
  \bibinfo{pages}{595--599}.
\newblock
\showISBNx{9781450349451}
\urldef\tempurl%
\url{https://doi.org/10.1145/3172944.3173003}
\showDOI{\tempurl}


\bibitem[Ware(2012)]%
        {ware2012information}
\bibfield{author}{\bibinfo{person}{Colin Ware}.}
  \bibinfo{year}{2012}\natexlab{}.
\newblock \bibinfo{booktitle}{\emph{Information Visualization: Perception for
  Design}}.
\newblock \bibinfo{publisher}{Morgan Kaufmann Publishers Inc., San Francisco
  CA, United States}.
\newblock
\urldef\tempurl%
\url{https://doi.org/10.1016/C2009-0-62432-6}
\showDOI{\tempurl}


\bibitem[Wexler et~al\mbox{.}(2020)]%
        {wexler2019whatif}
\bibfield{author}{\bibinfo{person}{James Wexler}, \bibinfo{person}{Mahima
  Pushkarna}, \bibinfo{person}{Tolga Bolukbasi}, \bibinfo{person}{Martin
  Wattenberg}, \bibinfo{person}{Fernanda Vi{\'e}gas}, {and}
  \bibinfo{person}{Jimbo Wilson}.} \bibinfo{year}{2020}\natexlab{}.
\newblock \showarticletitle{The What-If Tool: Interactive Probing of Machine
  Learning Models}.
\newblock \bibinfo{journal}{\emph{IEEE Transactions on Visualization and
  Computer Graphics}} \bibinfo{volume}{26}, \bibinfo{number}{1}
  (\bibinfo{year}{2020}), \bibinfo{pages}{56--65}.
\newblock
\urldef\tempurl%
\url{https://doi.org/10.1109/TVCG.2019.2934619}
\showDOI{\tempurl}


\bibitem[Wong(2011)]%
        {Wong2011ColorBlindness}
\bibfield{author}{\bibinfo{person}{Bang Wong}.}
  \bibinfo{year}{2011}\natexlab{}.
\newblock \showarticletitle{Points of View: Color Blindness}.
\newblock \bibinfo{journal}{\emph{Nature Methods}} \bibinfo{volume}{8},
  \bibinfo{number}{6} (\bibinfo{year}{2011}), \bibinfo{pages}{441}.
\newblock
\urldef\tempurl%
\url{https://doi.org/10.1038/nmeth.1618}
\showDOI{\tempurl}


\bibitem[Xiao et~al\mbox{.}(2023)]%
        {xiao2023qualitative}
\bibfield{author}{\bibinfo{person}{Ziang Xiao}, \bibinfo{person}{Xingdi Yuan},
  \bibinfo{person}{Q.~Vera Liao}, \bibinfo{person}{Rania Abdelghani}, {and}
  \bibinfo{person}{Pierre-Yves Oudeyer}.} \bibinfo{year}{2023}\natexlab{}.
\newblock \showarticletitle{Supporting Qualitative Analysis with Large Language
  Models: Combining Codebook with {GPT-3} for Deductive Coding}. In
  \bibinfo{booktitle}{\emph{Companion Proceedings of the 28th International
  Conference on Intelligent User Interfaces}} \emph{(\bibinfo{series}{IUI '23
  Companion})}. \bibinfo{publisher}{Association for Computing Machinery},
  \bibinfo{address}{New York, NY, USA}, \bibinfo{pages}{75--78}.
\newblock
\showISBNx{9798400701078}
\urldef\tempurl%
\url{https://doi.org/10.1145/3581754.3584136}
\showDOI{\tempurl}


\bibitem[Xie et~al\mbox{.}(2024)]%
        {xie2024waitgpt}
\bibfield{author}{\bibinfo{person}{Liwenhan Xie}, \bibinfo{person}{Chengbo
  Zheng}, \bibinfo{person}{Haijun Xia}, \bibinfo{person}{Huamin Qu}, {and}
  \bibinfo{person}{Chen Zhu-Tian}.} \bibinfo{year}{2024}\natexlab{}.
\newblock \showarticletitle{WaitGPT: Monitoring and Steering Conversational LLM
  Agent in Data Analysis with On-the-Fly Code Visualization}. In
  \bibinfo{booktitle}{\emph{Proceedings of the 37th Annual ACM Symposium on
  User Interface Software and Technology}} (Pittsburgh, PA, USA)
  \emph{(\bibinfo{series}{UIST '24})}. \bibinfo{publisher}{Association for
  Computing Machinery}, \bibinfo{address}{New York, NY, USA}, Article
  \bibinfo{articleno}{119}, \bibinfo{numpages}{14}~pages.
\newblock
\showISBNx{9798400706288}
\urldef\tempurl%
\url{https://doi.org/10.1145/3654777.3676374}
\showDOI{\tempurl}


\end{thebibliography}

\appendix
\onecolumn %

\appendix %

\section{Snapshots of ChromaScribe}

\begin{figure}[H]
    \centering
    \includegraphics[width=\linewidth]{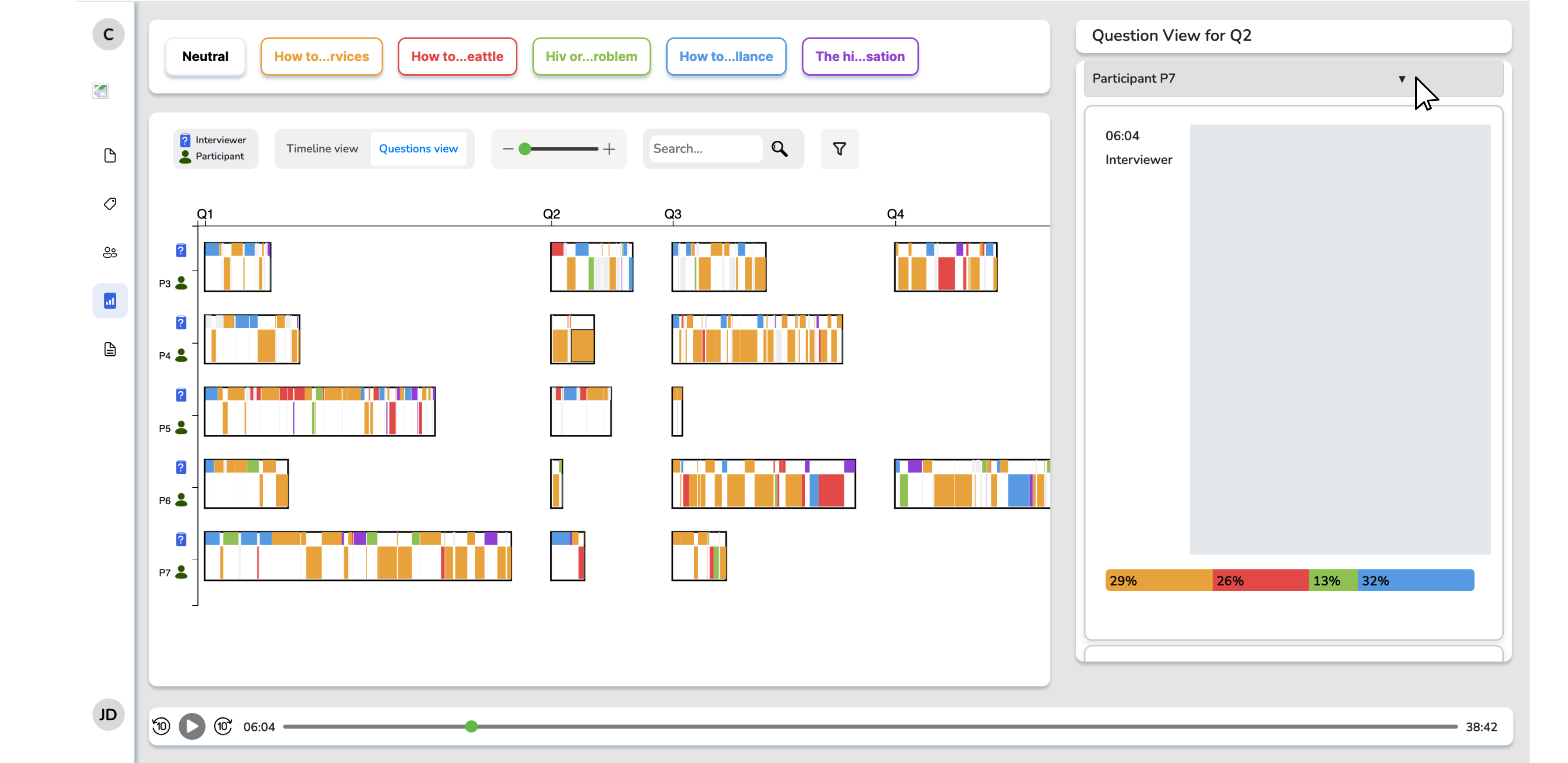}
    \caption{Question-and-Answer (Q\&A) view of \textit{ChromaScribe}. Responses to the same interviewer prompt (Q1--Q4) are vertically aligned across interviews for rapid cross-case comparison. Each row contains paired speaker bars (upper = interviewer, lower = interviewee), with segments colored according to the highest-scoring code (gray = uncoded). Selecting a segment in the visualization panel opens the corresponding transcript excerpt in the right panel and moves the audio playhead to the exact timestamp. \emph{Note: Transcript text is masked to preserve confidentiality.}}
    \label{fig:q_view main}
    \Description{Screenshot of ChromaScribe's question-and-answer view. Interview rows align question and answer segments across cases on the left, while a linked transcript and audio panel appears on the right. Transcript text is masked.}
\end{figure}

\section{Summary of Findings and Design Implications}
\begin{table}[H]
\revadd{
\begingroup
\centering
\setlength{\tabcolsep}{6pt}
\renewcommand{\arraystretch}{1.32}
\caption{Summary of Key Findings and Corresponding Design Implications}
\label{tab:discussion_summary}
\small
\begin{tabularx}{\linewidth}{@{}>{\raggedright\arraybackslash}p{0.44\linewidth} >{\raggedright\arraybackslash}X@{}}
\toprule
\rowcolor{rowhead}
\textbf{Key Empirical Finding} & \textbf{Design Implication for AI-QDA} \\
\midrule
\rowcolor{white}
Participants used color-coded timelines to jump to specific thematic moments rather than scrolling linearly. & To support goal-driven navigation, synchronize audio, text, and visualizations to provide ``details on demand'' without losing context. \\
\rowcolor{rowalt}
Some participants interpreted the visual density of a code as signifying its analytical importance. & Clearly distinguish frequency from significance; link aggregates back to raw qualitative evidence to prevent misleading quantification. \\
\rowcolor{white}
Participants envisioned using a visual summary to share findings with non-expert stakeholders or cross-disciplinary teams. & Provide a presentation-oriented visualization with features for annotation, simplification, and accessible communication. \\
\rowcolor{rowalt}
The non-tech group tended to request more detailed explanations than the tech-related group, while participants across the sample requested concrete data-practice disclosures. & Offer configurable explanations and concrete data-practice disclosures; distinguish implemented source traceability from provenance histories and uncertainty displays proposed for future systems. \\
\rowcolor{white}
Participants gave favorable initial usability ratings and completed 125 of 126 task attempts. Of these completions, 49 involved minor or major issues. & Pair source-grounded interaction with concise onboarding, clearer navigation cues, and visible action feedback; treat these results as formative rather than comparative evidence. \\
\bottomrule
\end{tabularx}
\endgroup
}
\end{table}

\section{Post-Study Questionnaire: System Usability Scale (SUS) Results}

\begin{figure}[ht]
  \centering
  \includegraphics[width=1.0\textwidth]{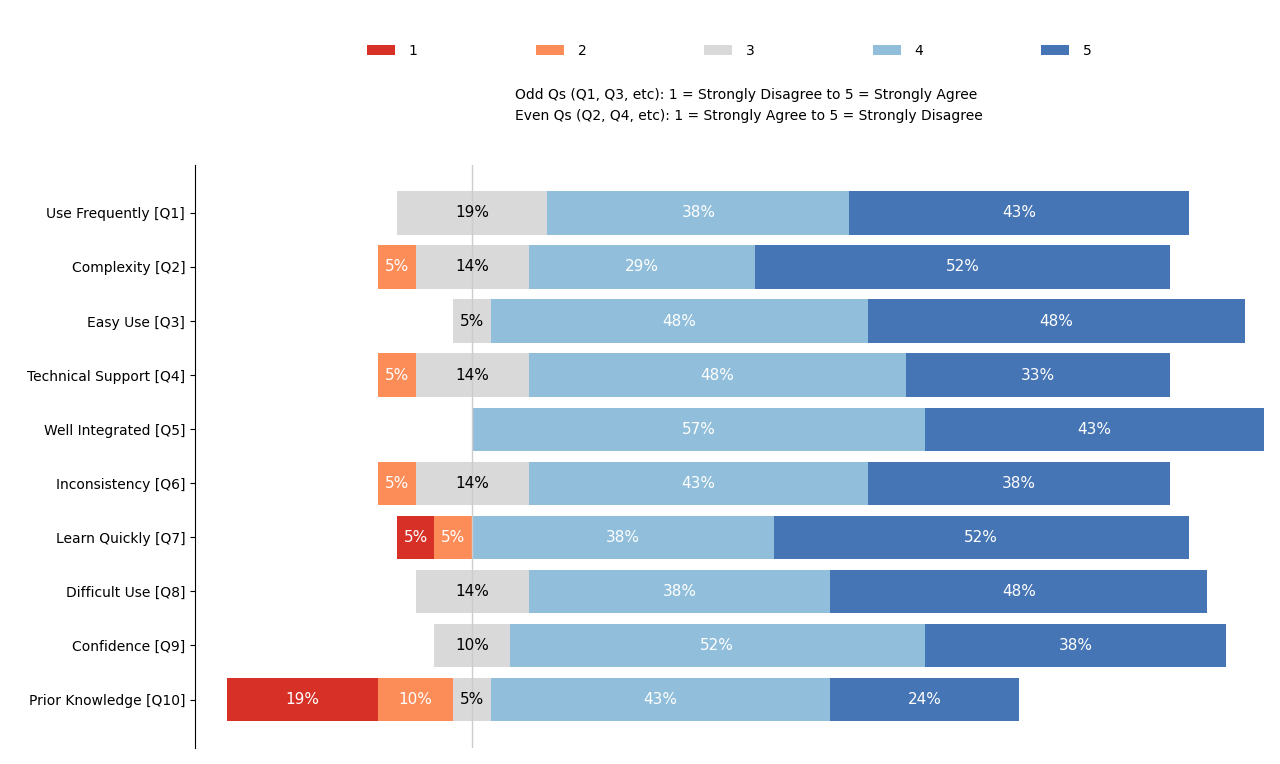}
  \caption{Distribution of responses to the ten System Usability Scale items. Negatively worded items are reverse-coded so that higher scores reflect more favorable usability perceptions.}
  \label{fig:sus-graph}
  \Description{Diverging stacked bars show the distribution of 21 responses to each of the ten SUS items after negative items are oriented so that higher scores indicate more favorable usability. Q10 shows the widest spread.}
\end{figure}

\noindent\textbf{Overview.} Figure~\ref{fig:sus-graph} presents the response distribution for each SUS item as a diverging bar chart. Negatively worded items are reverse-coded so that higher values consistently indicate better usability. Overall, participants tended to agree with positive statements and disagree with negative ones, indicating favorable usability perceptions.

\begingroup
\setlength{\tabcolsep}{6pt}
\renewcommand{\arraystretch}{1.25}
\begin{table}[htbp]
\centering
\caption{Means and Sample Standard Deviations for SUS Items}
\label{tab:sus_avg_scores}
\label{fig:avg-likert-scale-SUS-graph}
\small
\begin{tabularx}{\linewidth}{@{}>{\raggedright\arraybackslash}X S[table-format=1.2] S[table-format=1.2]@{}}
\toprule
\rowcolor{rowhead}
\multicolumn{1}{c}{\textbf{SUS questionnaire item}} &
\multicolumn{2}{c}{\textbf{Item score (1--5; higher = better)}} \\
\rowcolor{rowalt}
& \multicolumn{1}{c}{\textbf{Mean}} & \multicolumn{1}{c}{\textbf{SD}} \\
\midrule
\rowcolor{white}
\textbf{Q1.} I think that I would like to use this tool frequently. & 4.24 & 0.77 \\
\rowcolor{rowalt}
\textbf{Q2.} I found the tool unnecessarily complex. & 4.29 & 0.90 \\
\rowcolor{white}
\textbf{Q3.} I thought the tool was easy to use. & 4.43 & 0.60 \\
\rowcolor{rowalt}
\textbf{Q4.} I think that I would need the support of a technical person to be able to use this tool. & 4.10 & 0.83 \\
\rowcolor{white}
\textbf{Q5.} I found the various functions in this tool were well integrated. & 4.43 & 0.51 \\
\rowcolor{rowalt}
\textbf{Q6.} I thought there was too much inconsistency in this tool. & 4.14 & 0.85 \\
\rowcolor{white}
\textbf{Q7.} I would imagine that most people would learn to use this tool very quickly. & 4.29 & 1.06 \\
\rowcolor{rowalt}
\textbf{Q8.} I found the tool very cumbersome to use. & 4.33 & 0.73 \\
\rowcolor{white}
\textbf{Q9.} I felt very confident using the tool. & 4.29 & 0.64 \\
\rowcolor{rowalt}
\textbf{Q10.} I needed to learn a lot of things before I could get going with this tool. & 3.43 & 1.47 \\
\midrule
\rowcolor{rowhead}
\revadd{\textbf{Mean participant-level SUS score (0--100)}} & \multicolumn{1}{c}{\textbf{79.88}} & \multicolumn{1}{c}{} \\
\bottomrule
\end{tabularx}
\end{table}
\endgroup

\renewcommand\theadfont{\normalsize\bfseries}
\renewcommand\arraystretch{1.2}

\section{Participant Overview}

\begingroup
\newcolumntype{L}[1]{>{\raggedright\arraybackslash}p{#1}}
\newcommand{\yearshead}{\parbox[c][\height][c]{1cm}{\centering\textbf{Years\\Exp.}}}
\small
\setlength{\tabcolsep}{2.8pt}
\renewcommand{\arraystretch}{1.20}
\begin{longtable}{|r|L{0.33\linewidth}|L{0.15\linewidth}|c|L{0.33\linewidth}|}
\caption{Participants, their research disciplines, education levels, years of qualitative research experience, and prior QDA frameworks and tools. Soc. Science = Social Science; PH = Public Health.}
\label{tab:participant-summary}
\label{fig:participants}\\
\hline
\rowcolor{rowhead}
\textbf{P(id)} \rule{0pt}{3.5ex} &
\textbf{Research Disciplines / Primary Research Topics} &
\textbf{Education Level} &
\yearshead &
\textbf{QDA framework (tools) used}\\
\hline
\endfirsthead
\hline
\rowcolor{rowhead}
\textbf{P(id)} \rule{0pt}{3.5ex} &
\textbf{Research Disciplines / Primary Research Topics} &
\textbf{Education Level} &
\yearshead &
\textbf{QDA framework (tools) used}\\
\hline
\endhead
\rowcolors{2}{rowalt}{white}
P1  & {\textcolor{Red}{\faUsers}} Older adults; social connection; social support & Bachelor's degree & 2 & Thematic coding, Grounded theory (Google Doc, Excel, Microsoft)\\
\rowcolor{rowalt} P2  & {\textcolor{techColor}{\faLaptopCode}} Game studies; playability; deceptive patterns in video games & PhD & 3 & Thematic coding, In-Vivo coding, Grounded theory, Axial/focused coding (Nvivo) \\
P3  & {\textcolor{techColor}{\faLaptopCode}} Tech-adjacent; human attention on deepfake videos & Master's degree & 1 & Grounded theory (Atlas.ti)\\
\rowcolor{rowalt} P4  & {\textcolor{techColor}{\faLaptopCode}} Accessibility & Bachelor's degree & 1.5 & Thematic coding, Grounded theory (Manually) \\
P5  & {\textcolor{Red}{\faUsers}} Outreach; accessibility between deaf and hearing people & Other & 1 & - \\
\rowcolor{rowalt} P6  & {\textcolor{techColor}{\faLaptopCode}} Sound evaluation (tonality, spatiality, quality, cultural tendency) & Master's degree & 6 & Grounded theory,Discourse analysis (Manually) \\
P7  & {\textcolor{techColor}{\faLaptopCode}} Social informatics; privacy; online communities; adolescents & PhD & 7 & Thematic coding,In-Vivo coding,Discourse analysis (Manually) \\
\rowcolor{rowalt} P8  & {\textcolor{Red}{\faUsers}} Soc. science; AAC tech for people with language disabilities & PhD & 4 & Thematic coding (MaxQDA)\\
P9  & {\textcolor{Red}{\faUsers}} Soc. science/PH; communication or systems in education & Master's degree & 2.5 & Thematic coding, Grounded theory \\
\rowcolor{rowalt} P10 & {\textcolor{Red}{\faUsers}} Educational administration and management; teacher training & Master's degree & 7 & Thematic coding, In-Vivo coding, Discourse analysis (NVivo)\\
P11 & {\textcolor{Red}{\faUsers}} Sociology (qualitative research, marginalized groups) & Master's degree & 9 & - \\
\rowcolor{rowalt} P12 & {\textcolor{Red}{\faUsers}} Instructors' attitudes towards educational tools and pedagogy & PhD & 2 & Thematic coding(Atlas.ti, Google doc)\\
P13 & {\textcolor{techColor}{\faLaptopCode}} HCI; interactions between people and automated systems & PhD & 5 & Thematic coding,Grounded theory\\
\rowcolor{rowalt} P14 & {\textcolor{Red}{\faUsers}} Communication involving diverse linguistic backgrounds & PhD & 3.5 & Thematic coding, Discourse analysis (Atlas.ti, Microsoft word, Excel) \\
P15 & {\textcolor{techColor}{\faLaptopCode}} HCI; queer experiences of healthcare; violence on social media & Bachelor's degree & 4 & Thematic coding, In-Vivo coding, Axial/focused coding \\
\rowcolor{rowalt} P16 & {\textcolor{techColor}{\faLaptopCode}} Heart rate variability testing & Master's degree & 2 & Manual Coding \\
P17 & {\textcolor{techColor}{\faLaptopCode}} Mapping customer purchase behavior based on initial buys & Master's degree & 1 & Thematic coding,Axial/focused coding\\
\rowcolor{rowalt} P18 & {\textcolor{Red}{\faUsers}} Soc. science/PH; digital humanities; Indigenous community & Master's degree & 3 & In-Vivo coding (Atlas.ti, Manually) \\
P19 & {\textcolor{Red}{\faUsers}} Soc. science/PH; disability and accessibility; sociolinguistic identity & Master's degree & 10 & Thematic coding, Grounded theory, Axial/focused coding, Discourse analysis \\
\rowcolor{rowalt} P20 & {\textcolor{Red}{\faUsers}} Anthropology; health and tech; power; inequality & PhD & 15 & Thematic coding, In-Vivo coding, Discourse analysis (Nvivo)\\
P21 & {\textcolor{Red}{\faUsers}} Soc. science: awareness, acceptability, accessibility of HIV med. & Post-doctoral & 10 & Thematic coding, Grounded theory, Axial/focused coding (Nvivo) \\
\hline
\rowcolor{white}
\multicolumn{5}{|l|}{
    \footnotesize
    \begin{tabular}{@{}l@{}}
        \textbf{Legend:} {\textcolor{techColor}{\faLaptopCode}} = Tech-related \\
        {\textcolor{Red}{\faUsers}} = Non-tech
    \end{tabular}
} \\
\hline
\end{longtable}
\begin{flushleft}\footnotesize
The icon-based background grouping was created post hoc for exploratory analysis and should not be read as a disciplinary taxonomy.
\end{flushleft}
\endgroup

\section{Task Completion Status via Exploratory Session}
\noindent\textbf{Overview.} Table~\ref{tab:task-status-time-21} summarizes success categories and completion times for all six tasks and participants ($N=21$).

\begingroup
\setlength{\tabcolsep}{3.5pt}
\renewcommand{\arraystretch}{1.28}
\renewcommand\theadfont{\footnotesize\bfseries}
\begin{table}[H]
\centering
\begin{threeparttable}
\caption{Usability-task status and completion time across all participants ($N=21$)}
\label{tab:task-status-time-21}
\footnotesize
\begin{tabularx}{\linewidth}{@{}>{\raggedright\arraybackslash}X *{4}{>{\centering\arraybackslash}p{1.85cm}} *{2}{>{\centering\arraybackslash}p{1.45cm}}@{}}
\toprule
\rowcolor{rowhead}
\multicolumn{1}{c}{\textbf{Task}} &
\multicolumn{4}{c}{\textbf{Task outcome, count (\%)}} &
\multicolumn{2}{c}{\textbf{Completion time (mm:ss)}} \\
\rowcolor{rowalt}
& \thead{Complete\\success} & \thead{Minor\\issues} & \thead{Major\\issues} & \thead{Failure} & \thead{Mean} & \thead{SD} \\
\midrule
\rowcolor{white}
1. Setting up project
  & 14 (66.7\%) & 7 (33.3\%) & 0 (0\%) & 0 (0\%) & 02{:}44 & 02{:}18 \\
\rowcolor{rowalt}
2. Identifying Codes
  & 13 (61.9\%) & 6 (28.6\%) & 2 (9.5\%) & 0 (0\%) & 04{:}41 & 02{:}35 \\
\rowcolor{white}
3. Observing the Code Visualization
  & 11 (52.4\%) & 5 (23.8\%) & 4 (19.0\%) & 1 (4.8\%) & 02{:}13 & 01{:}06 \\
\rowcolor{rowalt}
4. Searching for term \& listening
  & 9 (42.9\%) & 12 (57.1\%) & 0 (0\%) & 0 (0\%) & 02{:}07 & 01{:}25 \\
\rowcolor{white}
5. Investigating question view
  & 15 (71.4\%) & 4 (19.0\%) & 2 (9.5\%) & 0 (0\%) & 01{:}51 & 01{:}07 \\
\rowcolor{rowalt}
6. Investigating transcript view
  & 14 (66.7\%) & 6 (28.6\%) & 1 (4.8\%) & 0 (0\%) & 03{:}36 & 01{:}18 \\
\midrule
\rowcolor{rowhead}
\textbf{Total}
  & \textbf{76} & \textbf{40} & \textbf{9} & \textbf{1} & \multicolumn{2}{c}{---\tnote{a}} \\
\bottomrule
\end{tabularx}
\begin{tablenotes}\scriptsize
\item[a] Task-specific times are reported above; a participant-level total was not available and was therefore not reconstructed by summing task SDs. The protocol named the four outcome labels but did not prespecify thresholds for minor versus major issues. Counts are descriptive; ``complete success'' denotes the no-issue category, and the other two completion categories retain the note taker's labels.
\end{tablenotes}
\end{threeparttable}
\end{table}
\endgroup

\section{AI Transparency Ratings and Exploratory Comparisons}

Participants answered the following six questions using anchored scales from 1 to 5. Supplementary Section~S3 reports descriptive summaries and documents the substitutions for missing ratings.

\begin{enumerate}
    \item How would you rate the transparency of ChromaScribe's AI-based automated coding process? \\
    \textit{(1 = not transparent at all, 5 = totally transparent)}

    \item How important do you think it is for researchers to understand the inner workings of AI models in QDA tools? \\
    \textit{(1 = not important at all, 5 = very important)}

    \item How much explanation would you want from ChromaScribe on the AI-generated codes and themes? \\
    \textit{(1 = no explanation needed, 5 = full transparency)}

    \item How confident are you in the AI-based QDA tool's ability to produce accurate and reliable results when analyzing qualitative data? \\
    \textit{(1 = not confident at all, 5 = very confident)}

    \item How important is it for the AI tool to indicate its level of confidence or uncertainty in the results it generates during qualitative data analysis? \\
    \textit{(1 = not important at all, 5 = very important)}

    \item How likely are you to use ChromaScribe if it becomes available in the future? \\
    \textit{(1 = very unlikely, 5 = very likely)}
\end{enumerate}

\subsection{Exploratory Comparisons with Mean Substitution}

We examined whether ratings varied by the post-hoc background grouping and years of qualitative research experience. Tables~\ref{tab:group-comparisons} and \ref{tab:experience-correlations} report every test, including Holm-adjusted values. One missing perceived-accuracy response was replaced with 2.80, and two missing confidence-indicator responses were replaced with 4.53; these values are the corresponding rounded observed-item means.

\begin{table}[H]
\centering
\caption{Mean-substituted Mann--Whitney comparisons for the two exploratory participant groups (tech-related vs. non-tech)}
\label{tab:group-comparisons}
\scriptsize
\setlength{\tabcolsep}{3.2pt}
\begin{tabular}{@{}lccrrrr@{}}
\toprule
\rowcolor{rowhead}
\textbf{Rating} & \textbf{Tech median [IQR]} & \textbf{Non-tech median [IQR]} & \textbf{$U$} & \textbf{$p$} & \textbf{$p_{\mathrm{Holm}}$} & \textbf{$r_{rb}$} \\
\midrule
Transparency & 4.00 [2.50, 5.00] & 2.00 [1.00, 4.13] & 73.5 & .170 & .511 & .36 \\
Inner workings & 4.00 [3.00, 5.00] & 5.00 [5.00, 5.00] & 26.0 & .025 & .123 & $-.52$ \\
Explanation & 3.50 [3.00, 4.00] & 5.00 [4.00, 5.00] & 24.5 & .030 & .123 & $-.55$ \\
Perceived accuracy & 3.00 [3.00, 4.00] & 2.00 [2.00, 2.85] & 88.0 & .014 & .084 & .63 \\
Confidence indicator & 5.00 [4.53, 5.00] & 5.00 [4.00, 5.00] & 58.0 & .775 & .903 & .07 \\
Future use & 5.00 [4.50, 5.00] & 4.75 [4.00, 5.00] & 64.0 & .452 & .903 & .19 \\
\bottomrule
\end{tabular}
\begin{flushleft}\footnotesize
Tech $n=9$ and non-tech $n=12$ for each comparison. Two-sided asymptotic tests used tie and continuity corrections. Positive rank-biserial $r_{rb}$ indicates higher tech-group ratings. No comparison remained below .05 after Holm correction across the six tests.
\end{flushleft}
\end{table}

\begin{table}[H]
\centering
\caption{Mean-substituted Spearman correlations with years of QDA experience}
\label{tab:experience-correlations}
\small
\begin{tabular}{@{}lrrrr@{}}
\toprule
\rowcolor{rowhead}
\textbf{Rating} & \textbf{$n$} & \textbf{$\rho$} & \textbf{$p$} & \textbf{$p_{\mathrm{Holm}}$} \\
\midrule
Transparency & 21 & $-.40$ & .073 & .290 \\
Inner workings & 21 & .31 & .178 & .535 \\
Explanation & 21 & .04 & .869 & 1.000 \\
Perceived accuracy & 21 & $-.63$ & .002 & .013 \\
Confidence indicator & 21 & $-.14$ & .553 & 1.000 \\
Future use & 21 & $-.45$ & .040 & .202 \\
\bottomrule
\end{tabular}
\begin{flushleft}\footnotesize
Two-sided tests; Holm correction applied across the six correlations. Only the perceived-accuracy association remained below .05 after correction.
\end{flushleft}
\end{table}

\section{Study Procedures}

\noindent\textbf{Overview.} Table~\ref{tab:study-procedures} presents the six study tasks in sequence, from project setup to visualization-based thematic exploration and customization. The figures that follow show the associated interface artifacts.

\begingroup
\setlength{\tabcolsep}{6pt}
\renewcommand{\arraystretch}{1.28}
\begin{table}[H]
\centering
\caption{Study scenarios and tasks used in the exploratory session}
\label{tab:study-procedures}
\small
\begin{tabularx}{\linewidth}{@{}>{\raggedright\arraybackslash}p{0.27\linewidth} >{\raggedright\arraybackslash}X@{}}
\toprule
\rowcolor{rowhead}
\textbf{Task} & \textbf{Participant activity} \\
\midrule
\rowcolor{rowalt}
\multicolumn{2}{@{}l@{}}{\textbf{Scenario 1: Setting Up and Organizing Your Project} \quad Early-stage qualitative research workflows} \\
\rowcolor{white}
\textbf{Task 1: Creating a New Project} & Participants created a project named \textit{HIV Interview Analysis}, imported transcript--audio pairs (P3–P7) from a local folder, matched each audio file to its corresponding transcript in the participant table, and confirmed successful upload and synchronization. \\
\rowcolor{white}
\textbf{Task 2: Identifying Codes} & Participants entered five interface-labeled categories: four predefined categories (e.g., \textit{“How to promote HIV prevention in Seattle”} or \textit{“How to get people services”}) and one participant-defined category. Each category was represented by keywords and treated as a code in the author-written analysis. \\
\rowcolor{rowalt}
\multicolumn{2}{@{}l@{}}{\textbf{Scenario 2: Visualizing and Exploring Insights} \quad Navigating and interpreting multimedia visualizations} \\
\rowcolor{white}
\textbf{Task 3: Observing the Code Visualization} & Participants applied the codes they had entered and used \textit{ChromaScribe}'s visualization panel to identify which interview contained the most segments assigned the \textit{HIV Prevention} code. They reported the corresponding interview number. \\
\rowcolor{white}
\textbf{Task 4: Listening to Audio from Visualizations} & Participants focused on the keyword \textit{blood test} in the timeline and listened to associated audio clips to understand descriptions of the HIV blood-testing process. They could pause the audio at any point and did not need to listen to entire clips. \\
\rowcolor{rowalt}
\multicolumn{2}{@{}l@{}}{\textbf{Scenario 3: Exploring Responses by Questions} \quad Filtering and interpreting responses to specific questions} \\
\rowcolor{white}
\textbf{Task 5: Investigating Responses to a Specific Question} & Participants located responses to Question 2, which asked interviewees whether they were familiar with the term \textit{HIV clusters}. Using \textit{ChromaScribe}’s question-based filter, they reviewed P6's responses and determined whether this participant demonstrated awareness of the term. Participants then reported their conclusion (“Yes” or “No”) to the session facilitator. \\
\rowcolor{rowalt}
\multicolumn{2}{@{}l@{}}{\textbf{Scenario 4: Customizing Codes and Filtering Data} \quad Navigating transcripts and applying custom coding strategies} \\
\rowcolor{white}
\textbf{Task 6: Applying Custom Codes in the Transcript View} & Participants located a transcript passage in which the interviewer described a detailed HIV-testing process. They highlighted the relevant text and created a custom code titled \textit{precise testing process} to annotate the passage. This task assessed users’ ability to manually identify and label nuanced content in the transcript interface. \\
\bottomrule
\end{tabularx}
\end{table}
\endgroup

\begin{figure}[ht]
    \centering    \includegraphics[width=1.0\linewidth]{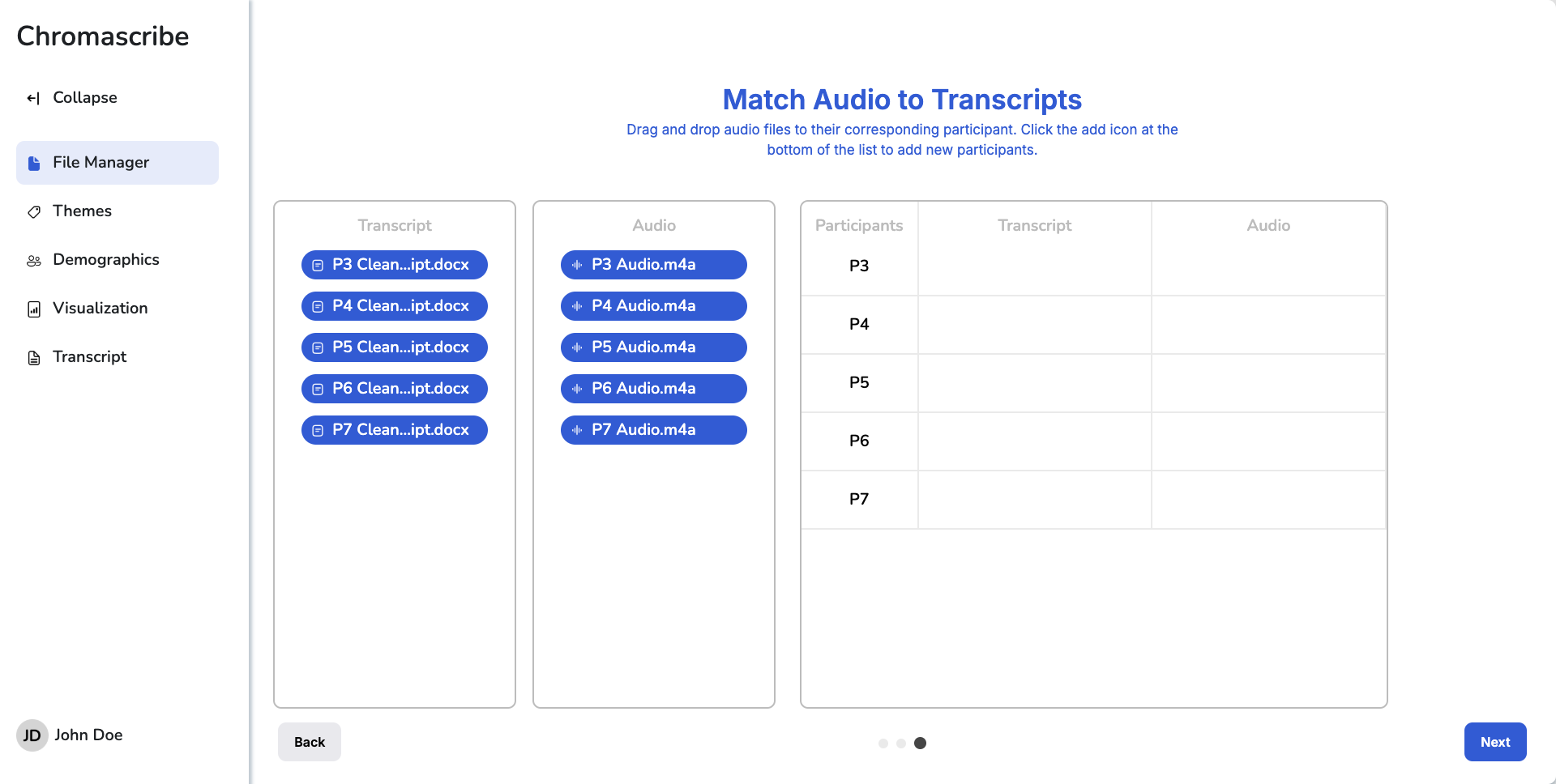}
    \caption{Scenario 1 snapshot showing how a project is created and organized.}
    \label{fig:scenario1_setup}
    \Description{Screenshot of ChromaScribe's project setup interface for creating a project and pairing transcript and audio files.}
\end{figure}

\begin{figure}[ht]
    \centering

    \begin{subfigure}[t]{\linewidth}
        \includegraphics[width=1.0\linewidth]{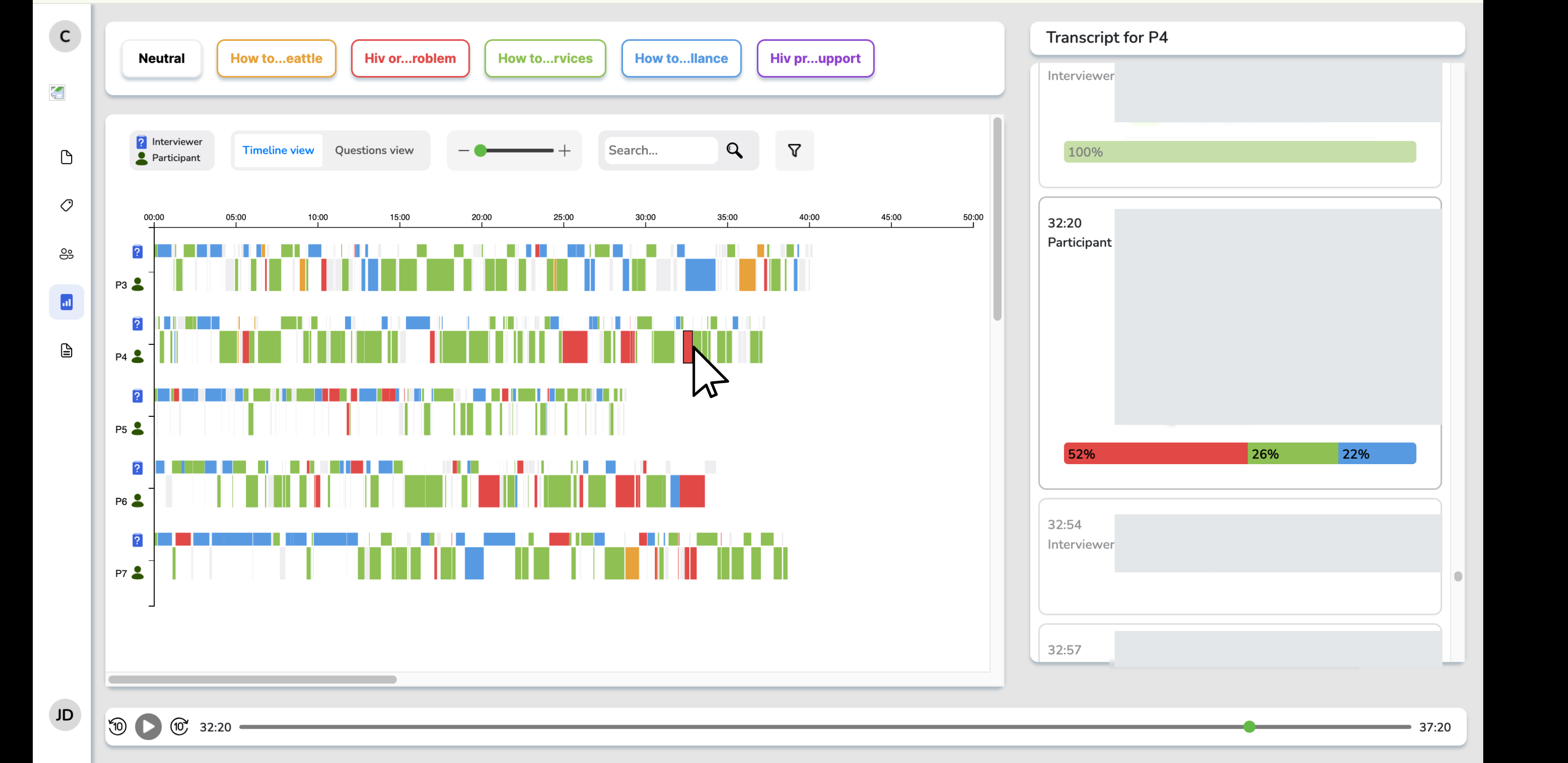}
        \caption{Initial overview without theme selection}
        \label{fig:scenario2_a}
    \end{subfigure}
   
    \begin{subfigure}[t]{\linewidth}
        \includegraphics[width=1.0\linewidth]{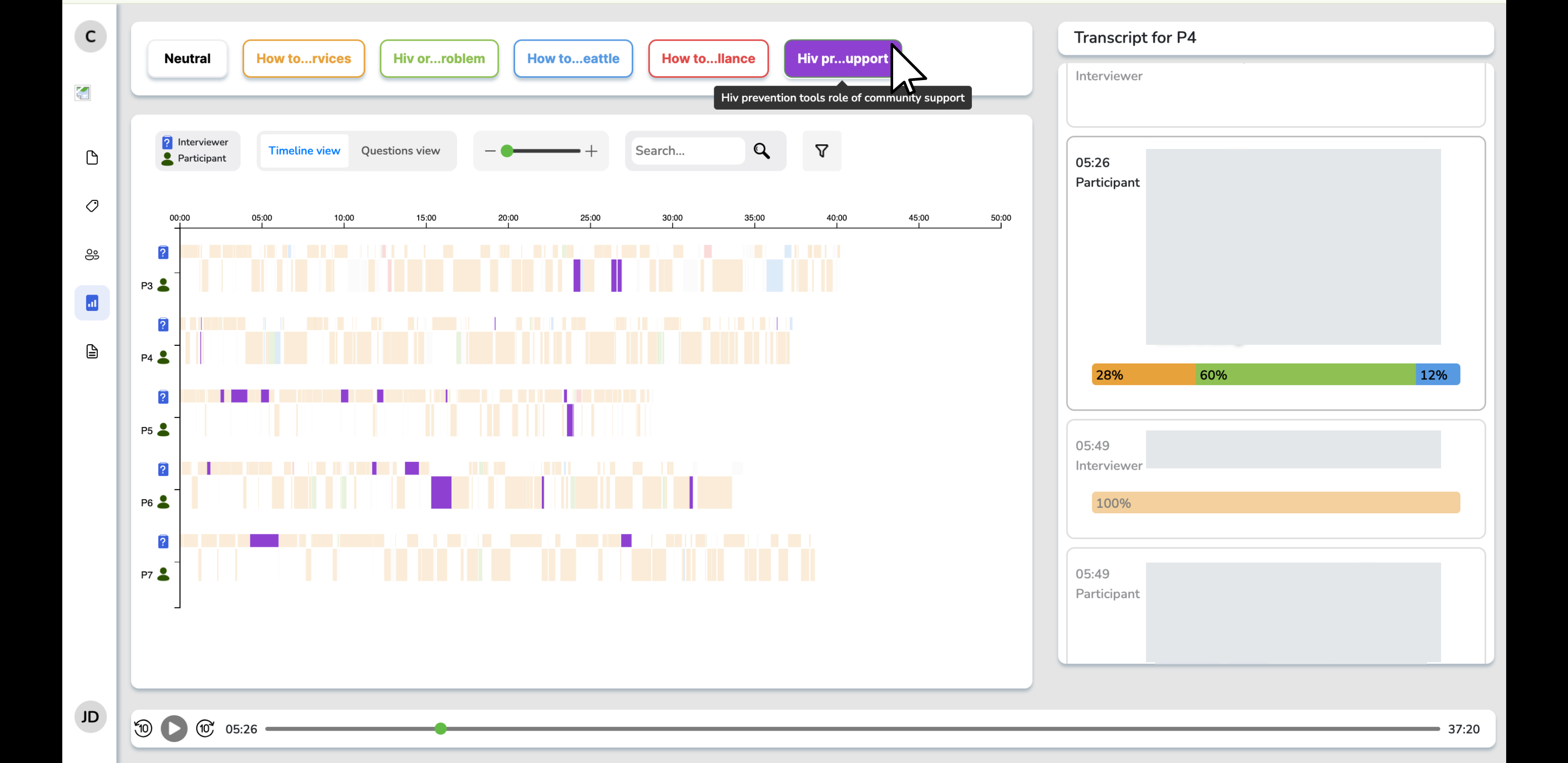}
        \caption{Filtered, drill-down view with theme selection}
        \label{fig:scenario2_b}
    \end{subfigure}

    \caption{Scenario 2 snapshot for visualizing and exploring insights: (a) initial overview and (b) filtered theme-based view.}
    \label{fig:scenario2_visualization}
    \Description{Two screenshots compare the full timeline overview with a filtered view in which one code category is selected.}
\end{figure}

\begin{figure}[ht]
    \centering
    \begin{subfigure}[t]{\linewidth}
        \includegraphics[width=1.0\linewidth]{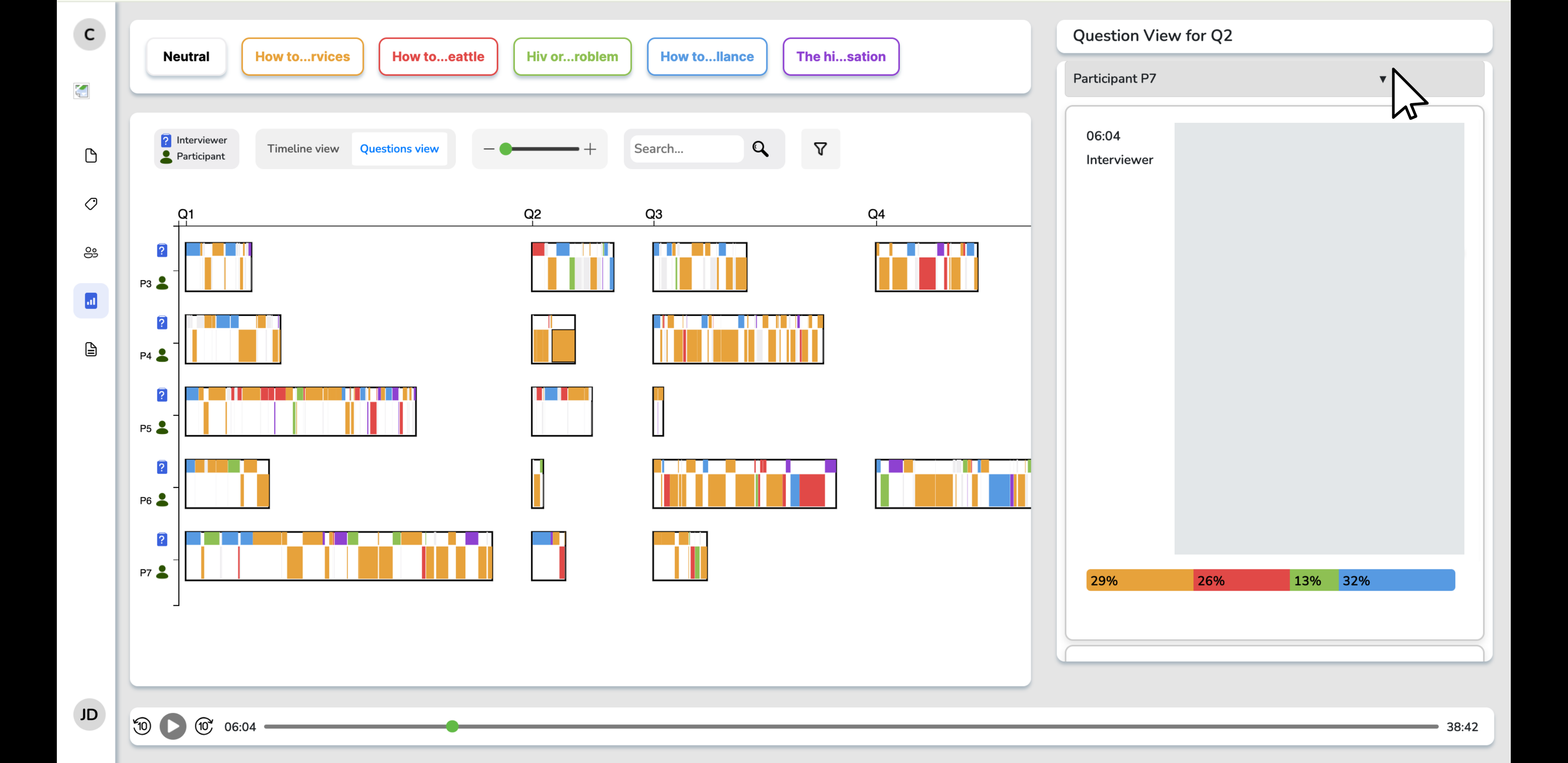}
        \caption{Scenario 3: Exploring responses by question}
        \label{fig:q_view_1}
    \end{subfigure}
    \vspace{0.5em}
    \begin{subfigure}[t]{\linewidth}
        \includegraphics[width=1.0\linewidth]{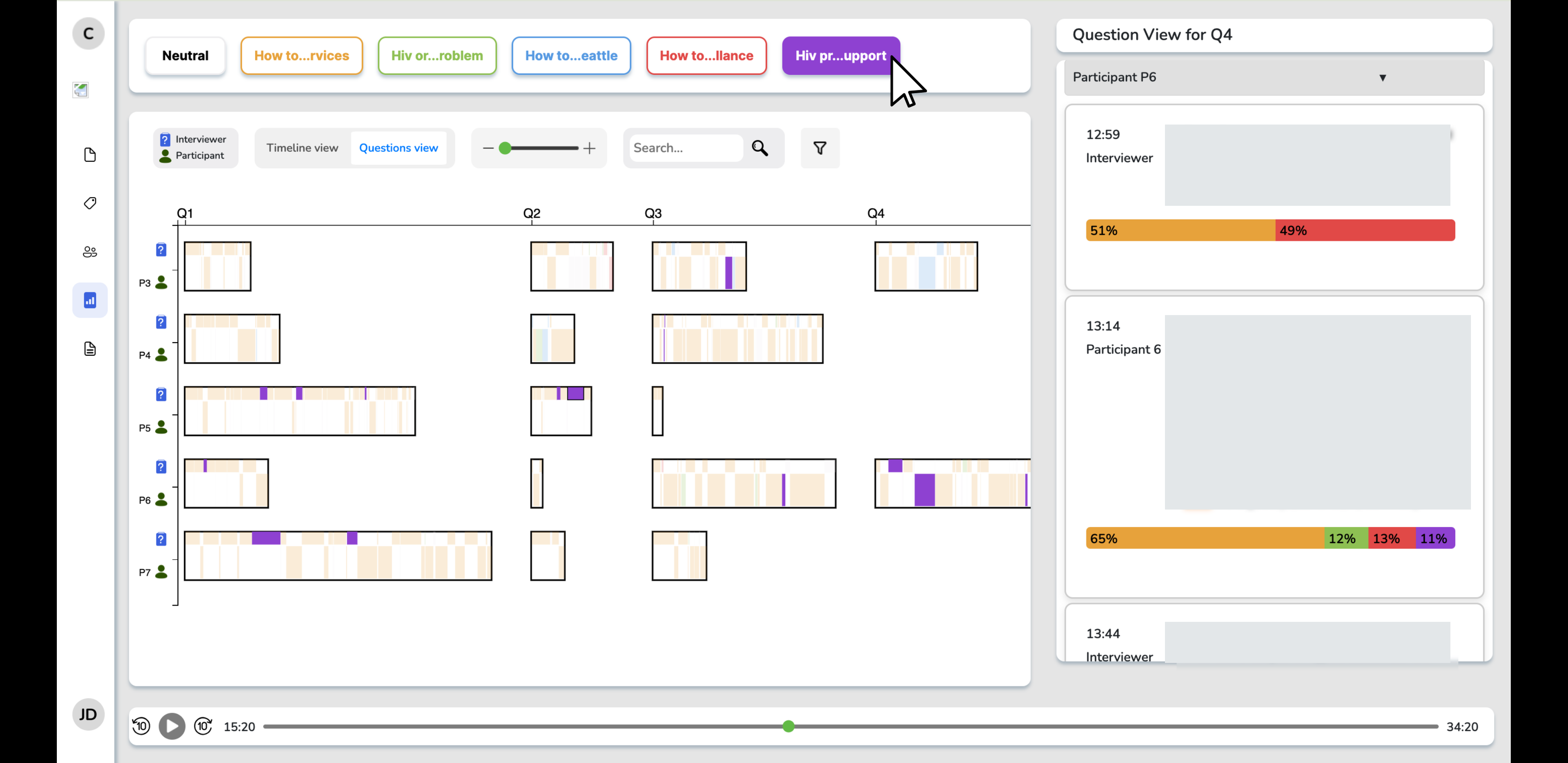}
        \caption{Scenario 3: Exploring responses to questions within a specific theme}
        \label{fig:q_view_2}
    \end{subfigure}
   
    \caption{Question-view navigation in Scenario 3: (a) responses aligned by question for cross-case comparison and (b) filtering that highlights specific thematic distributions.}
    \label{fig:question_view_scenario3}
    \Description{Two screenshots show question-aligned interview responses before and after filtering by a code category.}
\end{figure}

\begin{figure}[ht]
    \centering
    \includegraphics[width=1.0\linewidth]{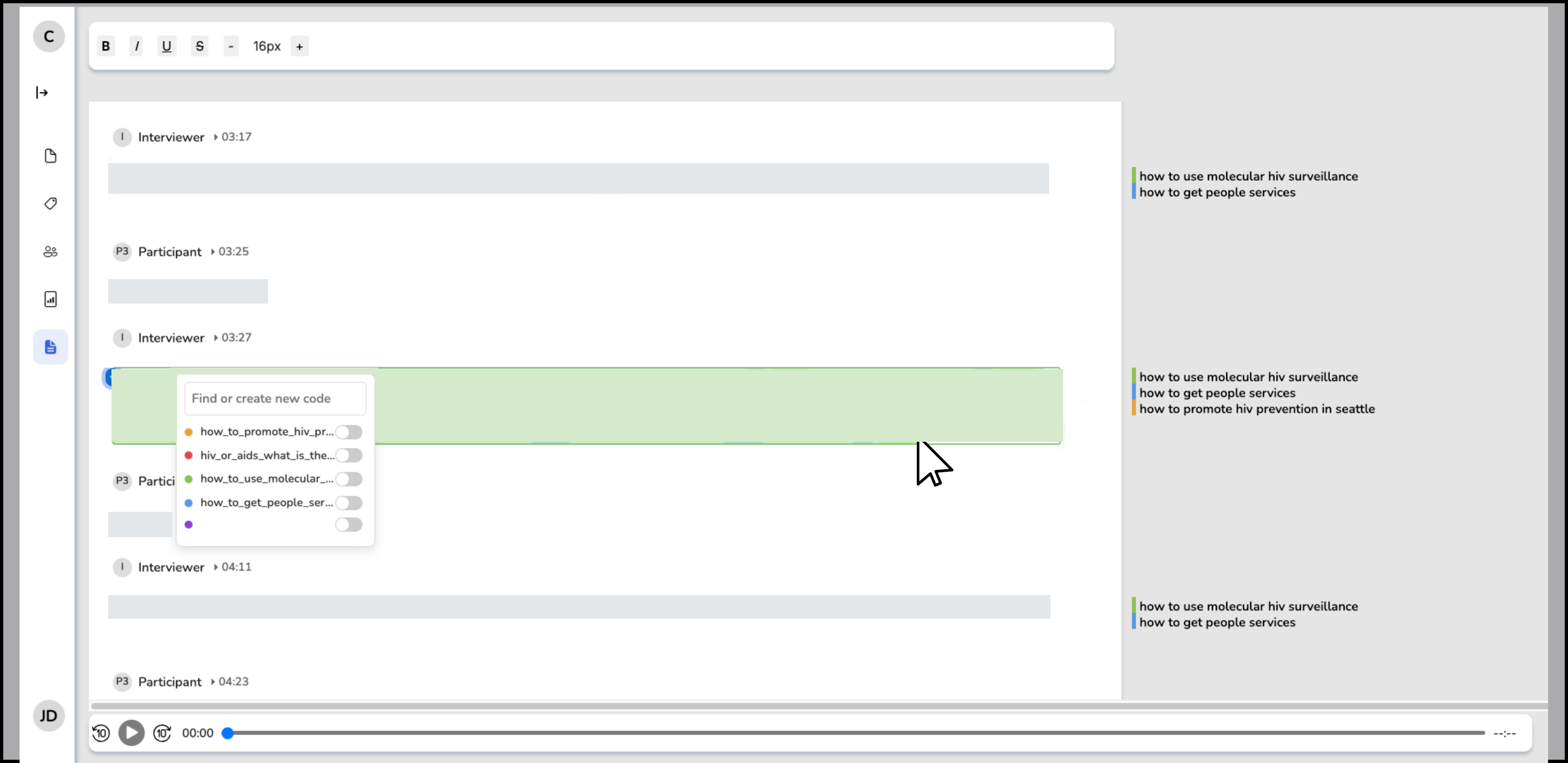}
    \caption{\textbf{Refining analysis in the transcript view (Scenario 4).} The interface enables researchers to filter data segments and customize the coding scheme by reviewing, modifying, and reassigning AI-assisted codes.}
    \label{fig:scenario4_custom_coding}
    \Description{Screenshot of the transcript view with controls for selecting text and reviewing, editing, or assigning codes.}
\end{figure}

\end{document}